\documentclass[10pt,aps,prd,twocolumn,showpacs,superscriptaddress,nofootinbib,nobibnotes,longbibliography,floatfix]{revtex4-2}

\usepackage[utf8]{inputenc}
\usepackage[T1]{fontenc}
\usepackage{bm}
\usepackage{mathtools,amsmath,amssymb,amsfonts,mathrsfs,eucal,graphicx,tensor,csquotes,accents,commath,chngcntr,siunitx,booktabs}
\usepackage[dvipsnames]{xcolor}
\usepackage[unicode]{hyperref}
\hypersetup{colorlinks=true, citecolor=MidnightBlue,
            linkcolor=MidnightBlue, urlcolor=MidnightBlue, linktocpage=true}
\usepackage[normalem]{ulem}
\usepackage{orcidlink}

\newcommand{\ip}[2]{\left(\,#1\,\middle|\,#2\,\right)}
\newcommand{\ii}{\mathrm{i}}
\newcommand{\code}[1]{\texttt{#1}}

\begin{document}

\title{Differentiable, GPU-accelerated surrogates of time-domain gravitational-waveform models with \code{romjax}}

\author{Saulo Albuquerque\,\orcidlink{0000-0003-2911-9358}}
\email{saulo.soares-de-albuquerque-filho@tat.uni-tuebingen.de}
\affiliation{Theoretical Astrophysics, IAAT, University of T\"ubingen, Auf der Morgenstelle 10, D-72076 T\"ubingen, Germany}

\author{I.\,Tosta e Melo\,\orcidlink{0000-0001-5833-4052}}
\affiliation{Department of Physics and Astronomy, University of Catania, Via S. Sofia, 95123 Catania, Italy}
\affiliation{Istituto Nazionale di Fisica Nucleare – Laboratori Nazionali del Sud, Via S. Sofia, 95125 Catania, Italy}

\date{\today}

\begin{abstract}
We present \code{romjax}, a framework that turns time-domain gravitational-waveform models, called only through their public interfaces,
into surrogates written as JAX functions: just-in-time compiled, batched on a
GPU, and differentiable. Every stage of the construction is a replaceable
component whose default is set by measurement. With the defaults, the surrogate follows the reduced-order-model recipe of Field \emph{et al.}: greedy reduced bases for the amplitude and phase of the dominant mode and for the higher modes in its co-rotating frame, and interpolation across parameters with a thin-plate spline, chosen after comparing it with Gaussian-process regression and feed-forward
neural networks. For SEOBNRv5HM, with
seven modes and 24\,000 training waveforms, the median mismatch is $1.7\times10^{-7}$; the
same pipeline gives $3.5\times10^{-8}$ for IMRPhenomTHM, $8.9\times10^{-6}$ for TEOBResumS and $5.4\times10^{-10}$ for the NRHybSur3dq8 control case. On
one GPU, all modes of a waveform cost 11--18\,$\mu$s and a likelihood 17--19\,$\mu$s. With the SEOBNRv5HM surrogate, a parameter-estimation run
reproduces \code{bilby}'s posterior for an injected signal in about 3 minutes on a single GPU, against $\mathcal O(10^2)$ hours on 16 CPU cores with the model itself. The surrogates can also be used directly in the JAX-native pipeline \code{jim}.
\end{abstract}

\maketitle

\section{Introduction}
\label{sec:intro}

In their observing runs so far, the LIGO, Virgo and KAGRA
detectors~\cite{LIGOScientific:2014pky,VIRGO:2014yos,KAGRA:2020tym,Capote:2024rmo,VIRGO:2026okv} have
reported hundreds of compact-binary signals~\cite{GWTC4, GWTC5}. A signal is first
found by matched-filter searches, which correlate the data with a bank of
template waveforms and raise a candidate when the signal-to-noise ratio
crosses a threshold~\cite{Allen:2005fk,Usman:2015kfa,Messick:2016aqy}. The
candidate is then vetted against the state of the instruments and the data
quality around it~\cite{LIGO:2021ppb}. Once it is accepted as a
gravitational wave (GW) (most often helped by its coincidence in several
detectors), its source is characterised by Bayesian parameter estimation
(PE)~\cite{Veitch2015,Ashton2019,Thrane:2018qnx}: a posterior distribution over
the parameters of the binary that produced the signal, which gives both their
values and their uncertainties.

For a quasi-circular binary these parameters are the two component masses
and the spins (up to six components, two when the spins are aligned with
the orbital angular momentum), together with seven extrinsic ones: the
luminosity distance, two sky angles, the inclination of the orbit to the line
of sight, the polarisation angle, and the time and phase of coalescence; for
neutron stars, the tidal deformabilities are added. The mass and spin of the
remnant follow from the component parameters through fits to numerical
relativity, and comparing them with the quasinormal-mode content of the
ringdown tests the no-hair property of black holes and, with it, general
relativity~\cite{LIGOScientific:2016lio,Isi:2019aib}.

When a binary contains neutron stars, an electromagnetic counterpart may
follow. GW170817~\cite{LIGOScientific:2017vwq} was followed 1.7\,s later by
the short gamma-ray burst GRB~170817A~\cite{LIGOScientific:2017zic}, and its
sky localisation guided the search that found the optical counterpart within
hours~\cite{LIGOScientific:2017ync}. The association rested on the
coincidence in time and the overlap of the sky regions, and the joint analysis
of the signals gave some of the tightest constraints yet on the neutron-star
equation of state~\cite{LIGOScientific:2018cki}. Follow-up campaigns of this
kind rely on rapid localisation~\cite{Singer:2015ema}, and the sooner a full
parameter-estimation run is available, the sooner its posterior can inform
them.

Parameter estimation is therefore the stage at which a detection becomes
astrophysical information, and it is also the most expensive one. Stochastic
samplers need $10^7$--$10^8$ evaluations of the likelihood, and each
evaluation generates a waveform. With the most accurate waveform models one
evaluation costs a tenth of a second of central processing unit (CPU) time, and an analysis takes days
to weeks on a cluster: the SEOBNRv5HM runs we compare against in
Sec.~\ref{sec:pe} took 98 and 177 hours on 16 cores. Catalogues are analysed
with several models to quantify waveform systematics~\cite{Purrer2020}, and
next-generation observatories, Cosmic Explorer~\cite{Reitze:2019iox} and
the Einstein Telescope~\cite{ET:2019dnz}, will observe longer, louder
signals at higher rates. The cost of accurate waveforms, and of the
likelihood built on them, is therefore a limiting resource. Several lines of
work have been proposed to reduce it. Reduced-order
models~\cite{Field2011,Field2014,Purrer2014,Purrer2016} and reduced-order
quadratures~\cite{Canizares2015,Smith2016} accelerate the waveform and the
likelihood on CPUs; relative binning~\cite{Zackay2018} and the marginalisation
of extrinsic parameters~\cite{Pankow2015,Lange2018,Wysocki2019} cut the
number or the cost of evaluations. More recently, machine-learning surrogates
have replaced the interpolation between the input parameters and the
coefficients of a principal-component basis of the waveform by regressors
built with neural networks~\cite{Schmidt2021,Tissino2023,Grimbergen2024}.
Network surrogates of the precessing models
NRSur7dq4~\cite{Purrer2026,Modrekiladze2026} and
SEOBNRv5PHM~\cite{Whittall2026} evaluate in about a millisecond, at median
mismatches of order $10^{-4}$, and NRHJSur3dq8~\cite{Prasad2026} is an
aligned-spin numerical-relativity surrogate built from Gaussian-process fits
with near-analytic derivatives. Amortised neural posterior
estimation~\cite{Dax2021,Green:2020dnx,Gabbard:2019rde,Dax:2022pxd} goes further and replaces the
likelihood by a trained network.

Another way to speed up waveform evaluation, and therefore parameter
estimation, is to move to graphics processing units (GPUs) \cite{Alvey:2026jwn}, with just-in-time compilation, batched
evaluation and automatic differentiation. \code{ripple}~\cite{Edwards2023}
provides differentiable phenomenological waveforms in
\code{jax}~\cite{Jax2018}, and \code{jim}/\code{flowMC}~\cite{Wong2023}
provides gradient-informed samplers that use them. The same approach now
reaches beyond waveforms, as in \code{jester}'s GPU inference of the
neutron-star equation of state~\cite{Wouters2025}. Differentiable
implementations of machine-learning surrogates have also appeared
recently, notably \code{mlgw-jax}~\cite{FrattaleMascioli2026}, which includes a newly trained seven-mode SEOBNRv5HM surrogate and an interface, \code{GWgpu-jax}, to JAX-native samplers. \code{JaxNRSur}~\cite{JaxNRSur} reimplements
NRHybSur3dq8 and NRSur7dq4 directly in JAX.

Differentiable waveforms help beyond sampling. Forecasts of measurement errors and of the biases that
waveform systematics induce often rely on the Fisher matrix and the linear-signal
approximation~\cite{Finn:1992xs,Cutler:2007mi,Vallisneri:2007ev,Toubiana:2024car,Dhani:2024jja}, which need the derivatives of the waveform with respect to every parameter. Computed by finite differences, these depend on step sizes that must be tuned across a high-dimensional parameter space and can make the results unreliable~\cite{Vallisneri:2007ev,Harry:2021hls}; with a differentiable waveform they are exact, for the surrogate, and cost one backward pass. Such analyses then become simpler and more robust.

The most accurate models for aligned-spin signals, the effective-one-body integrators SEOBNRv5HM~\cite{Pompili2023} and TEOBResumS~\cite{Nagar2018}, are
distributed as compiled or Python routines, built for accuracy rather than for
batched, differentiable evaluation on an accelerator. The framework we present,
\code{romjax}, turns such models into surrogates written as JAX functions, and
so places them in the JAX ecosystem, which compiles for GPUs from Python. It is
modular: the construction is a sequence of stages, each stage is a component
the user can replace, and the output of each stage is the input of the next.
We measure how each choice affects the accuracy, the cost of a waveform and the cost of a likelihood, and set the defaults by those measurements. With the
final \emph{champion} defaults, the construction follows the reduced-order
recipe of Field \emph{et al.}~\cite{Field2011,Field2014}, on which
NRHybSur3dq8 is itself based; the recipe is not new. What we provide is
\begin{itemize}
  \item[(i)] an implementation, \code{romjax}, in which every stage is a replaceable component with a measured default, so that a new model needs only a backend $(q,\chi_1,\chi_2)\mapsto h_{\ell m}(t)$;
  \item[(ii)] the measurements that choose those defaults; and
  \item[(iii)] the surrogate as a JAX function, just-in-time compiled, batched with \code{vmap} and differentiable, for four models built on
  unrelated principles.
\end{itemize}
The surrogate is a surrogate of a model's \emph{output}, reached through its
released interface, not a reimplementation of its internals. It is therefore
model-agnostic: one construction, with the same defaults, serves effective-one-body, phenomenological and numerical-relativity source models.
The speed comes from the construction itself: evaluating the surrogate replaces the integration of the model's equations by dense linear algebra (a
kernel evaluation against the training centres, two matrix products and a
fixed set of transforms), which is what JAX's accelerated linear algebra
compiler (\code{XLA}) compiles well and what GPU hardware is built for. The
surrogate thus reaches high performance without reimplementing the source
model's equations. For other time-domain waveform models, a user can build new
surrogates by providing only the model's output interface, and other choices
of the reduced-order recipe or of the interpolation method can be explored,
with their own trade-offs between accuracy and cost. This makes the approach
applicable to a broad range of time-domain waveform models.

\code{romjax} differs from the JAX surrogates available so far, \code{JaxNRSur}
and \code{mlgw-jax}, in two ways: it is not tied to one source model, as
\code{JaxNRSur} is, and it regresses with an interpolant rather than a
network, as \code{mlgw-jax} does. We study the latter choice in
Sec.~\ref{sec:choices_regressor}; for these smooth sources and three
parameters, it sets the accuracy the surrogate reaches.

Three results extend beyond the models we use. First, the choices that set a
surrogate's accuracy are few: the way the reduced basis is built does not
matter at the tolerances we use, but the regression does. A thin-plate-spline
radial-basis-function interpolant ties a Gaussian process and, in our setting (three parameters and $\mathcal O(10^4)$ training waveforms), reaches mismatches one to two orders of magnitude below those of the feed-forward networks we tested on the smooth sources; the networks lose mostly on the phase of the dominant mode, whose error every higher mode inherits. Second, the
accuracy a surrogate reaches follows how its source is built, from closed-form
fits to an integrated ODE with an attached merger-ringdown. Third, the
surrogate's error map locates where its source is not smooth in its
parameters.

Our main application is a surrogate, or reduced-order model, of SEOBNRv5HM
with its seven modes. It reaches the model's own integration tolerance, inside
a likelihood that costs $17\,\mu$s on one GPU, and for an injected signal it
reproduces the posterior obtained with \code{bilby}~\cite{Ashton2019} from the
original waveform model. Its error, weighted by the noise spectrum of the
fourth observing run, is indistinguishable from the model's below a
signal-to-noise ratio of about 250 for 90\% of systems, and its gradients,
checked against finite differences of the model, are accurate enough for the
gradient-based samplers of \code{jim}. We apply the same procedure to a second
effective-one-body model, TEOBResumS. For further comparison we build two more
surrogates: one of the time-domain phenomenological approximant IMRPhenomTHM,
which is already written in closed form, and one of NRHybSur3dq8, a model that
is itself a surrogate, as a control case. This last application shows the
accuracy limit of our framework.

This paper is organised as follows. Section~\ref{sec:models} introduces the
kinds of time-domain waveform models used in GW data analysis
and the four source models used in this work; Sec.~\ref{sec:surrogate}
presents the framework, stage by stage, from the training design to the
likelihood; Sec.~\ref{sec:choices} describes how accuracy is measured and the
measurements that set the defaults; Sec.~\ref{sec:fourmodels} presents the four
final surrogates and the performance of the framework on each;
Sec.~\ref{sec:cost} reports the computational costs; and Sec.~\ref{sec:pe}
presents GPU-accelerated parameter estimation with the SEOBNRv5HM surrogate.
Section~\ref{sec:conclusions} concludes, with a planned extension to precessing
spins.

\section{Waveform models and their surrogates}
\label{sec:models}

Waveform modelling aims to predict the full GW strain emitted
by a source for any given set of parameters. This prediction is central to
parameter estimation: by Bayes' theorem, the \emph{posterior} distribution of
the parameters follows from comparing the model's prediction with the data,
and this comparison is encoded in the likelihood. In GW
astronomy the likelihood is usually built by assuming Gaussian detector noise
for the residual between the data and the model,
\begin{equation}
p(d|\theta) \propto \exp\Bigg[-\frac{1}{2} \sum_i \int_{-\infty}^{\infty} df \frac{|d_i(f) - h_i(\theta;f)|^2}{\sigma_i^2(f)}\Bigg],
\end{equation}
where $d_i$ is the data in the $i$-th detector, $h_i(\theta;f)$ the model
prediction for parameters $\theta$, and $\sigma_i^2$ the noise variance, which
for stationary noise is set by the detector's power spectral density (PSD).

Evaluating this likelihood requires a model $h_i(\theta)$ that predicts the
waveform for any set of parameters $\theta$. Several kinds of models exist, and
we review the main ones here. The first and most fundamental is numerical
relativity (NR), which solves the Einstein equations for the last orbits,
merger and ringdown of a
binary~\cite{Pretorius:2005gq,Campanelli:2005dd,Baker:2005vv}. It is the most
accurate description we have, but a single simulation takes weeks to months on
a supercomputer and covers only the last tens of orbits, and catalogues of
simulations sample the parameter space sparsely~\cite{Boyle:2019kee}. The
post-Newtonian (PN) approximation is also grounded entirely in first
principles. It expands the dynamics and the radiation in the orbital velocity
and gives closed-form waveforms that are cheap and accurate during the
inspiral~\cite{Blanchet:2013haa}, but the expansion breaks down as the binary
approaches merger.

Effective-one-body (EOB) models resum the PN information into the motion of an
effective particle in a deformed black-hole
spacetime~\cite{Buonanno:1998gg,Buonanno:2000ef}, attach a merger-ringdown, and
calibrate the result to NR. SEOBNRv5HM~\cite{Pompili2023} integrates the
Hamiltonian equations of the effective particle in a deformed Kerr metric,
with radiation reaction, as an ordinary differential equation (ODE); it builds
the inspiral-plunge multipoles from factorised, resummed PN expressions with
calibrated non-quasicircular corrections, and attaches a phenomenological
merger-ringdown at a time predicted from the remnant and an NR-calibrated
offset. TEOBResumS~\cite{Nagar2018,Nagar2024Dali} has the same structure, with
different choices of resummation and of attachment. EOB models cover the whole
signal, at the price of an ODE integration for every waveform, and they carry
the numerical noise of their integrator and the parameter dependence of their
attachment.

Phenomenological models need no integration. IMRPhenomTHM~\cite{Estelles2020}
writes the amplitude and phase of each mode directly in the time domain as
closed-form functions of time and parameters, with coefficients fitted to NR
and EOB waveforms, so the map from parameters to waveform is smooth by
construction. NR surrogates interpolate the simulations
themselves~\cite{Varma2019NRHyb,Varma2019NRSur}.
NRHybSur3dq8~\cite{Varma2019NRHyb} covers hybridised NR simulations (PN and EOB
inspirals joined to NR) with mass ratios up to 8 and aligned spins up to 0.8;
it models each mode in the co-orbital frame on a reduced basis, with empirical
interpolation in time and Gaussian-process fits across
parameters~\cite{Field2014}.

Surrogates and reduced-order models make the accurate models cheaper.
Reduced bases entered GW modelling with the greedy
construction of Ref.~\cite{Field2011}, which showed that a compact basis of
actual training waveforms represents a whole family to a prescribed accuracy;
surrogate models added interpolation in time and fits across parameters to
evaluate new waveforms cheaply~\cite{Field2014}. P\"urrer's frequency-domain
reduced-order models of the SEOBNR family~\cite{Purrer2014,Purrer2016} made
those models usable in production parameter estimation. Regression methods for
the fit across parameters have been compared~\cite{Setyawati2020}, and
MLGW~\cite{Schmidt2021} and Refs.~\cite{Grimbergen2024,Tissino2023} replace it
by neural networks for higher modes, with the JAX port
\code{mlgw-jax}~\cite{FrattaleMascioli2026}. Implemented in JAX, a surrogate
becomes a function that can be compiled, batched and differentiated together
with the likelihood that uses it, which is what a GPU sampler needs.

We apply the framework to the four models above: SEOBNRv5HM, TEOBResumS,
IMRPhenomTHM and NRHybSur3dq8. All four describe quasicircular binary black
holes with spins aligned with the orbital angular momentum, through the
multipoles $h_{\ell m}(t)$ of the radiation, and all four are calibrated to NR.
They differ in how they are built, and for this paper that is what matters: it
sets how smooth the map from parameters to waveform is, and therefore the
accuracy a surrogate of the model can reach (Sec.~\ref{sec:fourmodels_summary}).
We use seven modes, $(\ell,|m|)=(2,2),(2,1),(3,3),(3,2),(4,4),(4,3),(5,5)$, for
SEOBNRv5HM, TEOBResumS and NRHybSur3dq8, and the five modes of IMRPhenomTHM,
$(2,2),(2,1),(3,3),(4,4),(5,5)$. NRHybSur3dq8 is itself a surrogate, built with
the construction this paper reuses, and is therefore our control case
(Sec.~\ref{sec:fourmodels_nrsur}).

\section{The surrogate framework}
\label{sec:surrogate}

\begin{figure*}[t]
\centering\includegraphics[width=\textwidth]{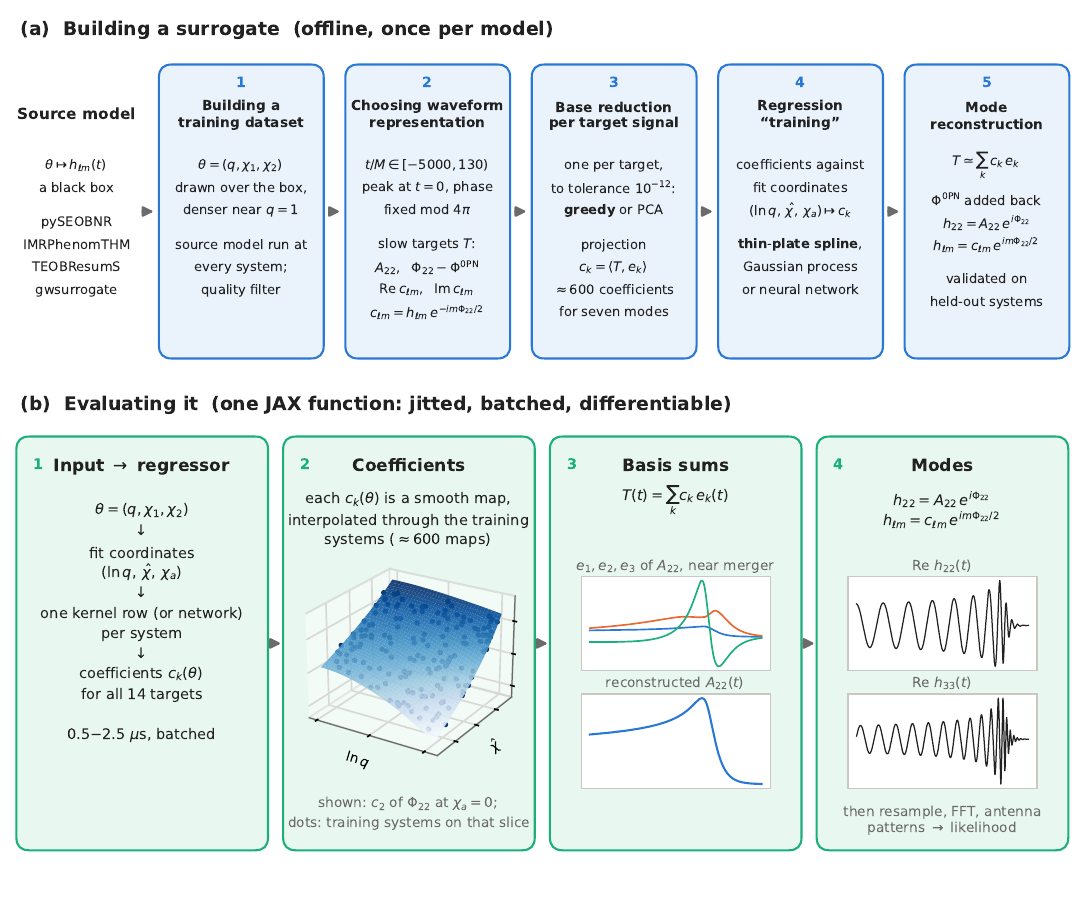}
\caption{The \code{romjax} pipeline. (a) Building a surrogate, once per model:
the source model is called only through its public interface; each stage is a
configuration choice, with the defaults (bold) set by the measurements of
Sec.~\ref{sec:choices}. (b) Evaluating it: one JAX function, compiled, batched
and differentiable, from the parameters to the modes and the detector
templates. The plots are computed with the SEOBNRv5HM surrogate for the
system of Fig.~\ref{fig:modes}: one coefficient map (the second
coefficient of $\Phi_{22}$ as a function of $(\ln q,\hat\chi)$ at $\chi_a=0$,
with the training systems that lie close to the $\chi_a=0$ slice shown as
dots); three basis vectors of $A_{22}$ near merger, with the reconstructed
$A_{22}$ in the lower panel; and the real parts of $h_{22}$ and $h_{33}$.}
\label{fig:pipeline}
\end{figure*}

In \code{romjax}, a surrogate is built for each model by a pipeline of five
sequential stages (Fig.~\ref{fig:pipeline}): (1) a design for the training
dataset; (2) a representation of the modes by smooth target functions; (3) a
reduced basis for each target, on which every training system is expanded as a
linear combination of the basis vectors; (4) the interpolation (or regression)
of the basis coefficients across the input parameters; and (5) the
reconstruction of the time-domain modes, which are then evaluated inside the
likelihood. Each stage offers several interchangeable algorithms, with one
default production choice; the workflow itself stays the same. The
alternatives are configuration flags chosen by the user, not code changes. The
configurations measured to be best are presented in Sec.~\ref{sec:choices}.

The core idea of the design is to replace the simulation of time-domain
waveforms by operations built strictly on matrix products. At execution time
this exposes the main source of speed in \code{JAX}, its accelerated linear
algebra compiler \code{XLA}, which is particularly effective for batched
computations on GPUs. As noted above, the operations themselves are not new;
what is new is combining this workflow with an optimised JAX backend for
GPU-accelerated inference.


The package is about 2\,700 lines of Python in \code{src/romjax}, divided into
two groups: surrogate \emph{training} and surrogate \emph{execution}. The
\emph{training} code runs once per model, on CPUs, and is written in
\code{numpy} and \code{scipy}; automatic differentiation is neither used nor
needed there. After the source model is called through its public interface,
the pipeline follows the five stages of Fig.~\ref{fig:pipeline}. Its modules
are:
\begin{itemize}
\item \textbf{source model}: \code{sources}, one backend per model, calls the model through its public interface and fixes its conventions (units, phase reference, mode signs);
\item \textbf{training dataset}: \code{design} draws the training parameters; \code{grid} defines a common time grid; \code{dataset} stores the modes of every system on that grid; and \code{quality} rejects the systems where the model itself misbehaves;
\item \textbf{representation}: \code{coords} gives the fit coordinates and the leading-order (0PN) post-Newtonian trend that is subtracted from the phase; \code{representation} turns the modes into target functions;
\item \textbf{basis reduction}: \code{reduction} builds one greedy (or PCA) basis per target and projects every system on it, turning each target of each system into a set of coefficients;
\item \textbf{regression}: \code{regression} fits the coefficients of all training systems as functions of their input parameters, with a thin-plate spline, a Gaussian process or a neural network;
\item \textbf{mode reconstruction}: \code{build} runs the stages in order and writes the surrogate to one file; \code{validate} measures the mismatch of the reconstructed modes on held-out systems.
\end{itemize}

The \emph{execution} code runs the trained surrogate, from the parameters to
the likelihood. It is pure \code{jax.numpy}, so every step is compiled
(\code{jit}), batched (\code{vmap}) and differentiable (\code{grad}), and it is
designed for GPU-accelerated computation at \emph{inference time}. Its modules
are:
\begin{itemize}
\item \code{surrogate} loads the file with the trained regression matrices and the basis vectors of each target;
\item \code{coords} maps the input parameters to the fit coordinates, so that automatic differentiation reaches the raw input vector $(q,\chi_1,\chi_2)$;
\item \code{regression} predicts the basis coefficients of each target at new, user-given parameters, and multiplies them by their basis vectors;
\item \code{representation} adds the 0PN phase trend back and rebuilds the modes from the targets;
\item \code{detectors} gives the antenna patterns and geocentric time delays, as line-for-line translations of \code{bilby}'s code;
\item \code{likelihood\_onefft} sums the modes in the time domain, builds the two polarisations, projects them onto the detectors' antenna patterns and returns $\ln\mathcal L$ with one FFT (\code{jnp.fft}); \code{likelihood} holds the data, the resampling onto the data grid, and a per-mode variant that marginalises over $\phi_c$;
\item \code{sampling} defines the prior, the unconstrained coordinates and the call to the nested slice sampler; \code{jim} wraps a surrogate in \code{jim}'s conventions for parameter estimation with \code{flowMC}.
\end{itemize}
The modules \code{coords}, \code{representation} and \code{regression} appear
in both lists. The first two write each formula once, with the array module
passed as an argument, \code{xp}: \code{numpy} at training time and
\code{jax.numpy} at execution time, so that both use the same formula. A
regressor consists of two functions: \code{fit}, which trains it, and
\code{predict}, written in JAX, which evaluates it at new parameters. The
thin-plate spline is fitted once per model by one \code{numpy} solve
(\code{np.linalg.solve}); the Gaussian process and the network use JAX for the
gradients of their fits. Scripts generate the datasets, build every variant,
and regenerate every table and figure of this paper from the stored results.

In the rest of this section we describe the pipeline in more detail: the
training design, the conventions held fixed, the representation of the modes,
and the algorithms available at each stage. We also show how the surrogate
assembles the waveform at the end, for an efficient, compiled likelihood that
is evaluated in batches and differentiable end to end.

\subsection{Input parameters}
\label{sec:surrogate_design}

In general relativity the total mass of a binary is a scale factor: it
rescales time and amplitude. The surrogate is therefore a function of only
three intrinsic parameters, $(q,\chi_1,\chi_2)$, which we take in the box
$1\le q\le8$, $|\chi_i|\le0.8$. The total mass reenters only when the
surrogate's modes are placed on a detector's time grid.

\begin{figure}[t]
\centering\includegraphics[width=\columnwidth]{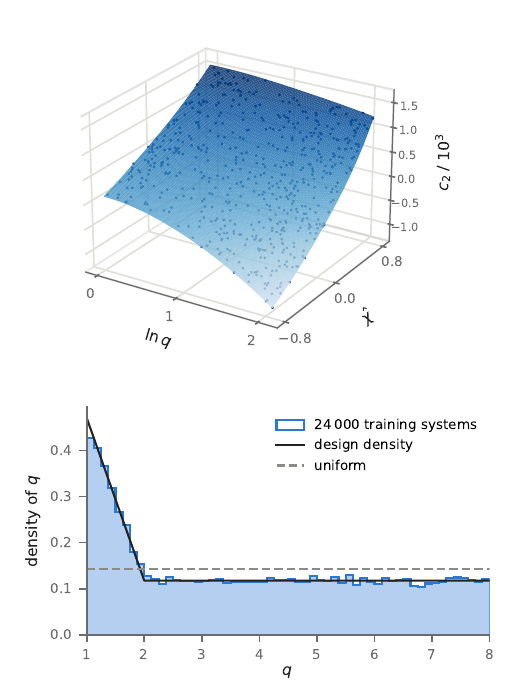}
\caption{Top: the second coefficient of the phase target $\Phi_{22}$, as predicted by the thin-plate spline, over $(\ln q,\hat\chi)$ at $\chi_a=0$, where
$\hat\chi=\chi_{\rm eff}$. The dots are the training systems within $0.01$ of that slice.
Bottom: the distribution in $q$ of the 24\,000 training systems of the SEOBNRv5HM champion (kernel density estimate). The design density (solid line) at $q=1$ is four times its value above $q=2$, and falls linearly to that value at $q=2$; the dashed line is a uniform draw of as many systems.}
\label{fig:design}
\end{figure}

Varma \emph{et al.}~\cite{Varma2019NRHyb} showed that the fits across
parameters are smoother in the coordinates
\begin{equation}\label{eq:varma_coef}
    \mathbf{\theta}=(\ln q,\hat\chi,\chi_a),
\end{equation}
where
\begin{align}
    &\hat\chi=[\chi_{\rm eff}-38\eta(\chi_1+\chi_2)/113]/(1-76\eta/113),\\
    &\chi_{\rm eff}=(q\chi_1+\chi_2)/(1+q),\\
    &\chi_a=(\chi_1-\chi_2)/2,\\
    &\eta=q/(1+q)^2.
\end{align}
The top panel of Fig.~\ref{fig:design} illustrates this smoothness: it shows
one basis coefficient of the phase of the $(2,2)$ mode, interpolated across the
coordinates of Eq.~\eqref{eq:varma_coef}.

At $q=1$, the exchange symmetry makes the targets stationary along
$\chi_1=\chi_2$, which can induce errors in the fits. To address this, the
density of training systems at $q=1$ is four times the uniform one, and falls
linearly to uniform at $q=2$. In a 24\,000-system SEOBNRv5HM training set,
this choice substantially improved the mismatch between the surrogate and the
model near $q=1$. The resulting distribution, and a kernel density estimate of
the drawn values of $q$, are shown in the bottom panel of
Fig.~\ref{fig:design}. A uniform distribution over the whole range of mass
ratio is also available to the user. The spins are drawn uniformly.

\subsection{Representation by target signals}
\label{sec:surrogate_representation}

Because the total mass also scales the waveform in time, all waveforms are
sampled on a grid of reduced time, $\tau=t/M$, with $M\equiv GM_{\rm tot}/c^3$
in the units used here. The grid is fixed as
\begin{align}\label{eq:grid}
    \tau\in[-5000,130), & & \Delta\tau=0.2,
\end{align}
with the peak of the amplitude of the $(2,2)$ mode at $\tau=0$.

To build the smooth targets used by the following stages, the strain is
expanded in multipoles on this grid,
\begin{equation}
  h_+(\tau) - \ii\,h_\times(\tau) = \sum_{\ell,m} h_{\ell m}(\tau)\,
    {}_{-2}Y_{\ell m}(\iota,\phi_c),
  \label{eq:multipoles_1}
\end{equation}
with ${}_{-2}Y_{\ell m}$ the spin-weighted spherical harmonics and $\phi_c$
the coalescence phase. For aligned spins $h_{\ell,-m} = (-1)^\ell h_{\ell
m}^{\,*}$, so only the $m>0$ modes need to be trained. Each mode is described
by two smooth \emph{target signals}. The $(2,2)$ mode is written in terms of
its amplitude $A_{22}$ and phase $\Phi_{22}$,
\begin{equation}
    h_{22}(\tau)=A_{22}(\tau)\, e^{\ii\Phi_{22}(\tau)}.
\end{equation}

Since the amplitude scales with the total mass and falls with the distance
$d$, its target is normalised by $d/M$ to geometric units. It is also
multiplied by a Planck taper,
\begin{equation}
 W(t)=\begin{cases}0 & t\le t_0\\
  \bigl[1+e^{z(t)}\bigr]^{-1},\quad z=\dfrac{t_1-t_0}{t-t_0}+\dfrac{t_1-t_0}{t-t_1}
  & t_0<t<t_1\\ 1 & t\ge t_1,\end{cases}
\end{equation}
with $t_0=-5000$ and $t_1=-4500$. $W$ is $C^\infty$, with every derivative
vanishing at both ends. It multiplies the amplitude and the co-orbital
targets, so the reconstructed waveform switches on smoothly and its Fourier
transform has no Gibbs ringing from the start of the window.

The phase of $h_{22}$ is the second target of this mode. It is harder to
normalise: it does not scale with the total mass, as $A_{22}$ does, and it
spans orders of magnitude, growing by $\mathcal O(10^2)$ radians over the
inspiral, with a strong dependence on the mass ratio. We therefore remove its
leading-order trend, the 0PN TaylorT3 phase, evaluated at $\max(-\tau,1)$,
i.e.\ counted back from the peak and held constant over the last $1\,M$
before it:
\begin{equation}
  P_{22}(\tau)=\Phi_{22}(\tau)-\Phi^{\rm 0PN}(\tau),\qquad
  \Phi^{\rm 0PN}(\tau)=\frac{2}{\eta}\Bigl(\frac{\eta\tau}{5}\Bigr)^{5/8}.
  \label{eq:phase_residual}
\end{equation}
The residual $P_{22}(\tau)$ is small and smooth in both time and parameters.
The trend is subtracted before the reduction and added back after it, so it
costs nothing in accuracy. Any smooth function of $(\eta,\tau)$ would do; its
accuracy only affects how compressible the residual is.

The higher modes $h_{\ell m}$ are rotated into the co-orbital frame, which
removes their fast orbital oscillation, already captured by the phase of the
$(2,2)$ mode:
\begin{equation}
  c_{\ell m}(\tau) = h_{\ell m}(\tau)\, e^{-\ii m \Phi_{22}(\tau)/2}.
  \label{eq:coorb}
\end{equation}
The real and imaginary parts of $c_{\ell m}$ are each a target, so every
higher mode is represented by $\mathrm{Re}\,c_{\ell m}$ and
$\mathrm{Im}\,c_{\ell m}$, which pass smoothly through zero where the odd-$m$
modes vanish ($q=1$, $\chi_1=\chi_2$).

This is the representation used for NRHybSur3dq8~\cite{Varma2019NRHyb}. The
targets of the surrogate are $A_{22}$, the phase residual $P_{22}$ of
Eq.~\eqref{eq:phase_residual}, and two per higher mode: 14 for a model with
seven modes and 10 for one with five (IMRPhenomTHM). Because
Eq.~\eqref{eq:coorb} divides by $e^{\ii m\Phi_{22}/2}$, the orbital phase at
the peak must be fixed modulo $4\pi$, not $2\pi$: on the wrong branch every
odd-$m$ target changes sign. Appendix~\ref{app:datasets} describes how this and
each backend's conventions are fixed.

All targets are then passed to the remaining training stages, the basis
reduction and the regression. For each target, the basis reduction finds a
greedy (or principal-component) orthonormal basis that captures, to a
prescribed accuracy, all the features of that target across the training set.
Every training system is then projected on these bases, and the projection
coefficients are stored. In the last training stage, the coefficients of all
training systems are regressed on the input parameters, and the resulting
interpolation matrices are saved for execution.

Finally, the grid of Eq.~\eqref{eq:grid} fixes the lowest frequency a template
contains. At the end of the start taper ($t=-4500\,M$) the $(2,2)$ mode of the
SEOBNRv5HM test systems is at $Mf=0.0052$--$0.0074$ (median $0.0056$), the
higher values at the largest mass ratios. With a detector band starting at
$f_\mathrm{low}=20$\,Hz, the $(2,2)$ mode therefore covers the whole band for
every system above a detector-frame total mass of $75\,M_\odot$
($57\,M_\odot$ for the median system); an $(\ell,m)$ mode starts at $m/2$ times
that frequency, so the $(3,3)$ mode covers the band above $112\,M_\odot$ and
the $(5,5)$ mode above $187\,M_\odot$. Below these masses the earliest part of
the signal is missing from the template (and from the training data alike); a
longer grid extends the range at a cost linear in its length.

\subsection{Reduced basis}
\label{sec:surrogate_basis}

A target sampled on $N_t\simeq2.6\times10^4$ points is described by
$\mathcal{O}(10^2)$ numbers once it is projected on a basis adapted to the
training set, which captures its most important features across the dataset.
We build one basis per target, and several algorithms can build it.
Principal-component analysis (PCA), one of the most widely used, takes the
leading singular vectors of the matrix of training targets, which by the
Eckart--Young theorem minimise the \emph{mean} squared projection error for a
given basis size; here it is truncated at the same worst-case tolerance as the
greedy basis. PCA applies directly to the raw training data and returns
uncorrelated axes (principal components) that preserve as much variance as
possible. In the spirit of MLGW~\cite{Schmidt2021}, the targets can also be
downsampled, either on their own or combined with PCA, onto fewer, non-uniform
time samples: dense near merger and sparse early on, where the targets vary
slowly and smoothly. The default in \code{romjax}, however, is the bottom-up
greedy algorithm of Refs.~\cite{Field2011,Field2014}, based on the modified
Gram--Schmidt process~\cite{Bjorck1967}. For each target it proceeds as follows:

\begin{enumerate}
\item Set every residual to its target, $r_i=T_i$, fix a tolerance $\varepsilon$ (here $10^{-12}$), and start from an empty basis.
\item Find the target the current basis represents worst, $k=\arg\max_i\|r_i\|^2$, and its residual $\sigma_n=\|r_k\|^2$.
\item If $\sigma_n<\varepsilon$, stop: every training target is represented to the tolerance.
\item Otherwise, add $e_{n+1}=r_k/\|r_k\|$ to the basis, remove the new direction from every residual, $r_i\leftarrow r_i-\langle e_{n+1},r_i\rangle\,e_{n+1}$, and return to step 2.
\end{enumerate}
Updating every residual in place (the ``modified'' part of Gram--Schmidt)
keeps the basis orthonormal to rounding, and each basis vector is the
orthogonalised part of an actual training target. Since the targets are
normalised to unit norm, $\|r_i\|^2$ is the fraction of target $i$ that the
basis misses.

The basis of each target is built from the first 1\,500 training systems,
$[T_1,\dots,T_{1500}]$, because the basis saturates: from 200 to 1\,500
systems the 14 SEOBNRv5HM bases grow only from 529 to 607 vectors, while the
regression keeps improving with more data and uses all of it
(Sec.~\ref{sec:choices_data}).

\begin{figure*}[t]
\centering\includegraphics[width=\textwidth]{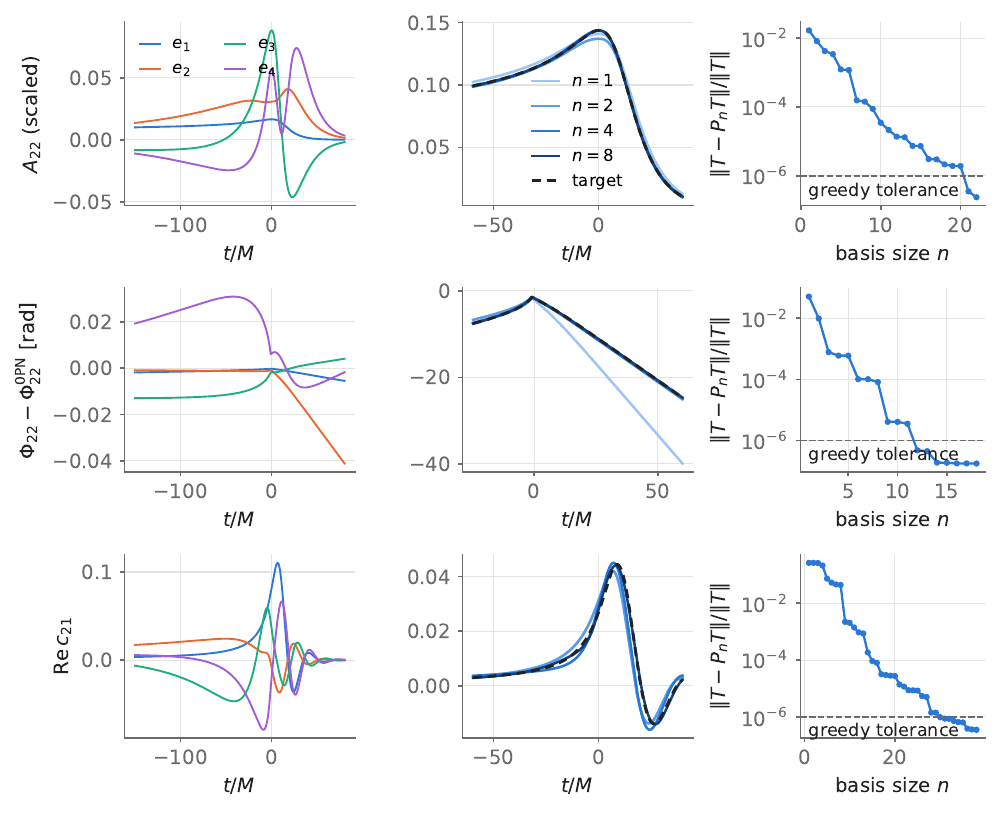}
\caption{The greedy reduced basis for the $(2,2)$ amplitude (top row), its phase residual (middle row; the phase minus its leading-order trend) and the real part of the co-orbital $(2,1)$ mode (bottom row) of the SEOBNRv5HM surrogate, on a system outside the training set (that of Fig.~\ref{fig:modes}). First column: the first four basis vectors $e_k$ near
merger, in the order the algorithm picked them (residual of the training targets, orthonormalised against the earlier ones). Second column: the target $T$ and its projection onto the first $n$ vectors, $\sum_{k\leq n}c_ke_k$ with
$c_k=\langle T,e_k\rangle$, close to the peak, where they differ most. Third column: the residual $|T-P_nT|$ along the whole target for the same $n$; the darkest curve is the full basis. Fourth column: the relative error against the basis size $n$; the horizontal line is the greedy tolerance (the worst training residual the basis guarantees).}
\label{fig:greedy}
\end{figure*}

Figure~\ref{fig:greedy} shows the first four greedy basis vectors of the two
targets of the dominant mode and of one higher-mode target, and their
projection of a system the basis never saw. The first vector is always a
training target (step 2 of the algorithm), and it already reproduces the
target to a few per cent; each new vector corrects what the previous ones
could not describe, mostly near merger. The projection error falls by orders
of magnitude within a handful of vectors (last column of
Fig.~\ref{fig:greedy}). When the error reaches the tolerance, the algorithm
stops and returns the full basis of that target. The coefficients
$c_k=\langle T,e_k\rangle$ of a target $T$ on its basis vectors $e_k$ are what
the regression predicts.

\subsection{Regression}
\label{sec:surrogate_regression}

With the reduced basis of each target in hand, the last training stage is the
regression. Every target of every training system is expanded on its basis,
which gives, for each system, a set of coefficients: the projections of its
targets on the basis vectors. The regression fits each of these coefficients,
independently, as a function of the three input parameters
$(\ln q,\hat\chi,\chi_a)$ of the training systems.

\code{romjax} offers three regressors: Gaussian process regression (GPR),
feed-forward neural networks (multilayer perceptrons, MLP), and radial-basis
function (RBF) interpolation. As in Refs.~\cite{Varma2019NRHyb,Varma2019NRSur},
the GPR uses a Mat\'ern-5/2 kernel with one length scale per input, with
hyperparameters tuned to maximum evidence over four starts. The neural
networks follow the MLGW choice~\cite{Schmidt2021}, one multilayer perceptron
per target, trained with AdamW (Adam~\cite{Kingma2015} with decoupled weight decay~\cite{Loshchilov2019}) with a warm-up and cosine decay; other
architectures and activation functions are also tested. The third regressor,
a radial-basis-function thin-plate spline (TPS), is the default, chosen after
a careful comparison (Sec.~\ref{sec:choices_regressor}). Regression methods
for waveform surrogates have been compared before~\cite{Setyawati2020}; here
the comparison is made on multi-mode waveforms, by the mismatch of the summed
signal, and traced to a mechanism.

The thin-plate spline is defined as follows. Consider $N$ training systems,
with inputs $x_i\in\mathbb{R}^3$ and vectors $y_i\in\mathbb{R}^K$ of
standardised coefficients. The interpolant is
\begin{equation}
  y(x)=\sum_{i=1}^{N}w_i\,\phi\bigl(\|x-x_i\|\bigr)+\sum_{\alpha}
  a_\alpha\,p_\alpha(x),
  \label{eq:tps}
\end{equation}
with the thin-plate kernel $\phi(r)=r^2\ln r$, $\phi(0)=0$, and $p_\alpha$ the
20 monomials of degree at most 3 in three variables.

The kernel has no length scale, so nothing is fitted before the weights. The
weights $W$ ($N\times K$) and the polynomial coefficients $A$ ($20\times K$)
follow from requiring that $y$ pass through every training point and that the
weights be orthogonal to the polynomials, which together form one linear
system,
\begin{equation}
  \begin{pmatrix}\Phi & P\\ P^{\mathsf T} & 0\end{pmatrix}
  \begin{pmatrix}W\\ A\end{pmatrix}
  =\begin{pmatrix}Y\\ 0\end{pmatrix},
  \label{eq:tps_system}
\end{equation}
with $\Phi_{ij}=\phi(\|x_i-x_j\|)$, $P_{i\alpha}=p_\alpha(x_i)$, and $Y$ the
$N\times K$ matrix of standardised coefficients. The matrix on the left
depends only on where the training points are, so one dense solve gives the
weights of all $K$ outputs at once; this solve is the whole of the training.

\subsection{The default surrogate}
\label{sec:surrogate_default}

This subsection follows the default production build, the configuration that
gives every champion of Sec.~\ref{sec:fourmodels}, from the training waveforms
to the evaluation of a new one.

\paragraph{Targets.} Each training system, placed on the grid of
Sec.~\ref{sec:surrogate_representation}, becomes a set of real curves of
$N_t=25\,650$ samples each, the targets. For seven modes they are
\begin{equation*}
  A_{22},\ P_{22}=\Phi_{22}-\Phi^{\rm 0PN},\ \mathrm{Re}\,c_{21},\ \mathrm{Im}\,c_{21},\
  \mathrm{Re}\,c_{33},\ \dots,\ \mathrm{Im}\,c_{55}.
\end{equation*}
Every later stage treats each target separately and identically: one basis,
one set of coefficients, and one set of output columns of the regression per
target.

\paragraph{Basis reduction.} The default is the greedy algorithm with modified
Gram--Schmidt. For SEOBNRv5HM it returns 22 vectors for $A_{22}$, 18 for
$P_{22}$ and 38 for ${\rm Re}\,c_{21}$; the higher modes, which carry more
structure through merger, need more vectors.

\paragraph{Coefficients.} With $E$ the $n\times N_t$ matrix whose rows are a
target's basis vectors, the target $T$ of every training system is projected,
$c=E\,T$, and the coefficients of all targets are concatenated into one vector
of $K$ numbers per system. For the four champions:
\begin{itemize}
\item SEOBNRv5HM: $K=607$; $A_{22}$ 22, $\Phi_{22}$ 18, higher-mode targets
  29--70;
\item IMRPhenomTHM (five modes, ten targets): $K=659$; $A_{22}$ 33,
  $\Phi_{22}$ 21, higher-mode targets 57--95;
\item TEOBResumS: $K=1\,161$; $A_{22}$ 32, $\Phi_{22}$ 22, higher-mode targets
  68--114;
\item NRHybSur3dq8: $K=1\,368$; $A_{22}$ 34, $\Phi_{22}$ 107, higher-mode
  targets 54--121.
\end{itemize}
Each coefficient is a function of the parameters, and because the targets are
smooth, so are the coefficients. The fit coordinates
$x=(\ln q,\hat\chi,\chi_a)$ of Sec.~\ref{sec:surrogate_design} and every
coefficient are standardised to zero mean and unit variance over the training
set, and the surrogate undoes this after each prediction at inference time.

\paragraph{Regression.} The coefficients are mapped to the fit coordinates
$(\ln q,\hat\chi,\chi_a)$ of every training system by a thin-plate spline. For
$N=24\,000$ the matrix takes 4.6\,GB, and for SEOBNRv5HM the solution
reproduces the training coefficients to $1.3\times10^{-8}$ of their standard
deviation. The surrogate stores the centres $x_i$, the weights $W$ and $A$,
the standardisation, and the bases $E$.

\paragraph{Evaluation.} For new parameters, the surrogate standardises the fit
coordinates, computes the $N$ kernel values $\phi(\|x-x_i\|)$, and multiplies
them by $W$ and the monomials by $A$: for SEOBNRv5HM a vector-matrix product
of $24\,000\times607$, about $1.5\times10^7$ multiply-adds, linear in the
number of training centres. It then undoes the standardisation, rebuilds each
target from its basis, $T\simeq E^{\mathsf T}c$, adds the trend
$\Phi^{\rm 0PN}$ back to the phase, and forms the modes from
$h_{22}=A_{22}e^{\ii\Phi_{22}}$ and Eq.~\eqref{eq:coorb}. Every step is a dense
linear-algebra operation, compiled by \code{XLA}, batched with \code{vmap} and
differentiable with \code{grad}; at $r=0$ the kernel is written so that its
gradient is finite.

\subsection{Recasting the waveform: the final surrogate}
\label{sec:surrogate_waveform}

The surrogate returns the modes $h_{\ell m}(t)$, scaled to the total mass and
resampled onto the data's time grid. The two polarisations seen by an observer
at inclination $\iota$ follow from the multipolar expansion of
Eq.~\eqref{eq:multipoles_1}. Writing $y_{\ell,\pm m}(\iota) \equiv
{}_{-2}Y_{\ell,\pm m}(\iota,0)$ and
\begin{equation}
  P_{\ell m} = y_{\ell m} + (-1)^\ell y_{\ell,-m},\qquad
  C_{\ell m} = y_{\ell m} - (-1)^\ell y_{\ell,-m},
\end{equation}
the pairs $(\ell,\pm m)$ combine into
\begin{align}
  h_+(t) &= \sum_{\ell,\,m>0} P_{\ell m}\,\mathrm{Re}\bigl[e^{\ii m\phi_c} h_{\ell m}(t)\bigr],\nonumber\\
  h_\times(t) &= -\sum_{\ell,\,m>0} C_{\ell m}\,\mathrm{Im}\bigl[e^{\ii m\phi_c} h_{\ell m}(t)\bigr].
  \label{eq:polarisations}
\end{align}
The modes are summed here, in the time domain, so everything that follows
costs the same whatever their number. Both polarisations are real, so one
complex transform $X=\mathrm{FFT}[h_++\ii h_\times]$ returns both by conjugate
symmetry,
\begin{equation}
  \begin{aligned}
  \tilde h_+(f)&=\tfrac12\bigl[X(f)+X^*(-f)\bigr],\\
  \tilde h_\times(f)&=\tfrac{1}{2\ii}\bigl[X(f)-X^*(-f)\bigr],
  \end{aligned}
  \label{eq:onefft}
\end{equation}
which are the exact spectra of the two real polarisations.

\subsection{The likelihood}
\label{sec:surrogate_likelihood}

For a network of detectors with stationary Gaussian noise of one-sided
spectral density $S_k(f)$, the log-likelihood of the data $s_k$ given a
template $h_k$ in detector $k$ is
\begin{equation}
  \ln\mathcal{L} = \sum_k \ip{s_k}{h_k}_k - \tfrac{1}{2}\sum_k \ip{h_k}{h_k}_k
                   + \text{const},
  \label{eq:whittle}
\end{equation}
with $\ip{a}{b}_k = 4\,\mathrm{Re}\int \tilde a^* \tilde b / S_k \,df$. The
template couples the polarisations of Eq.~\eqref{eq:onefft} to the detector,
\begin{equation}
  \tilde h_k(f) = \frac{1}{d_L}\bigl[F^+_k\,\tilde h_+(f) + F^\times_k\,\tilde h_\times(f)\bigr]\,
     e^{-2\pi \ii f (t_c + \Delta t_k - t_{\rm ref})},
  \label{eq:template}
\end{equation}
with the antenna patterns $F^{+,\times}_k(\alpha,\delta,\psi)$ and the delay
$\Delta t_k(\alpha,\delta)$ from the geocentre, and this $\tilde h_k$ is the
template that enters Eq.~\eqref{eq:whittle}. The parameters thus enter at
three places: the masses and spins through the surrogate, the inclination and
the coalescence phase in the time-domain sum~\eqref{eq:polarisations}, and the
distance, sky position, polarisation angle and time in~\eqref{eq:template},
after the transform. A likelihood costs one surrogate evaluation, one
transform whatever the number of modes, and the inner products
of~\eqref{eq:whittle}. With several values of $m$ the integral over $\phi_c$
has no closed form, so $\phi_c$ is sampled, uniformly on $[0,2\pi)$, as
\code{bilby} does with higher modes.

\section{Comparing and setting the default build}\label{sec:choices}

Each stage of the construction offers the user several alternatives. This
section measures how each choice affects cost and accuracy, and selects a
\emph{champion} choice for each stage. The comparisons use datasets built from
SEOBNRv5HM, IMRPhenomTHM and TEOBResumS; the NRHybSur3dq8 control case is
discussed on its own in Sec.~\ref{sec:fourmodels_nrsur}. The variants of
Secs.~\ref{sec:choices_basis}--\ref{sec:choices_regressor} use the variant
training sets of Sec.~\ref{sec:validation}; the dependence on the amount of
data, for the accuracy in Sec.~\ref{sec:choices_data} and for the cost in
Sec.~\ref{sec:choices_data_cost}, uses the dataset ladder.

\subsection{Comparison study, step by step}
\label{sec:validation}

Every surrogate is compared with its source model by the mismatch of the plus
polarisation, with all modes, at inclination $\pi/3$, on systems held out of
training, maximised over an overall phase with the time origin fixed at the
$(2,2)$ peak; we also report the $(2,2)$-only mismatch. The inner product is
the flat-noise overlap of the positive-frequency transforms over
$Mf\in[0.0081,0.2]$ ($27$--$680$\,Hz for $M=60\,M_\odot$); in these geometric
units the mismatch is the same for every total mass.

For each model, we draw 25\,000 systems once (seed 2026, with the density of
Sec.~\ref{sec:surrogate_design}) and generate them at the most accurate
settings of the model's own code: integrator tolerances
$10^{-13}$/$10^{-14}$ (relative/absolute) for SEOBNRv5HM and $10^{-14}$ for
TEOBResumS; IMRPhenomTHM and NRHybSur3dq8 integrate no ODE and have no such
setting. The first 24\,000 systems are eligible for training, and the training
set is the first 6\,000, 12\,000 or 24\,000 of them; rows 24\,000 onwards are
the test set. The three training sets are nested, and every model is trained
and tested on the same points of parameter space. For TEOBResumS a quality
filter removes the 5.1\% of systems where the model's mode attachment fails
(Appendix~\ref{app:datasets}), leaving 942 test systems and 5\,712, 11\,378
and 22\,785 training systems. This \emph{dataset ladder} is the protocol for
the results of Secs.~\ref{sec:choices_data}--\ref{sec:cost}. The comparisons of
pipeline variants in
Secs.~\ref{sec:choices_basis}--\ref{sec:choices_regressor}, which need many
builds, use one smaller training set per model (about 6\,000 systems; 11\,700
for SEOBNRv5HM, generated with the same settings), with its last 300 systems
held out. Table~\ref{tab:design} summarises the variants explored on this
training set.

\begin{table}[t]
\caption{SEOBNRv5HM, every variant of the pipeline: number of coefficients
and held-out $h_+$ mismatch over 300 systems. ``co'': higher modes in the
co-orbital frame; ``amp/pha'': higher modes as amplitude and phase. Only the
regressor moves the accuracy.}
\label{tab:design}
\centering\footnotesize
\begin{tabular}{lrccc}
\toprule
variant & $N_\mathrm{coef}$ & median & 90\% & max \\
\midrule
default: co, greedy, TPS & 615 & $1.5\times10^{-7}$ & $1.6\times10^{-6}$ & $6.2\times10^{-5}$ \\
+ downsampling & 613 & $1.6\times10^{-7}$ & $1.6\times10^{-6}$ & $6.2\times10^{-5}$ \\
amp/pha + PN residual & 611 & $1.6\times10^{-7}$ & $1.6\times10^{-6}$ & $6.2\times10^{-5}$ \\
both of the above & 609 & $1.6\times10^{-7}$ & $1.6\times10^{-6}$ & $6.2\times10^{-5}$ \\
PCA greedy tolerance & 573 & $1.6\times10^{-7}$ & $1.6\times10^{-6}$ & $6.2\times10^{-5}$ \\
PCA at the greedy size & 615 & $1.6\times10^{-7}$ & $1.6\times10^{-6}$ & $6.2\times10^{-5}$ \\
GPR & 615 & $1.5\times10^{-7}$ & $2.2\times10^{-6}$ & $3.2\times10^{-4}$ \\
MLP (default) & 615 & $6.1\times10^{-5}$ & $3.9\times10^{-4}$ & $3.9\times10^{-3}$ \\
MLGW-like & 569 & $5.1\times10^{-5}$ & $2.9\times10^{-4}$ & $1.8\times10^{-3}$ \\
MLP (tuned) & 615 & $2.5\times10^{-5}$ & $9.5\times10^{-5}$ & $6.1\times10^{-4}$ \\
MLP ($A_{22}$, $\Phi_{22}$ tuned) & 615 & $3.5\times10^{-6}$ & $1.8\times10^{-5}$ & $1.0\times10^{-4}$ \\
MLP (targets retuned) & 615 & $3.5\times10^{-6}$ & $1.8\times10^{-5}$ & $1.0\times10^{-4}$ \\
\bottomrule
\end{tabular}

\end{table}

The ladder's test set is split in two halves. Builds are ranked on the first,
and every number we report is from the second, so that choosing the best
build, the \emph{champion} of each model, does not bias its quoted accuracy.

The following subsections analyse the accuracy of each stage of the
construction. In Sec.~\ref{sec:choices_basis} we test the algorithms for basis
reduction and find that PCA and the greedy algorithm perform equally well.
This is revealing in itself: the greedy basis found by Gram--Schmidt and the
basis found by the singular value decomposition (SVD) of PCA span practically
the same subspace of the targets. The same analysis shows that \emph{the basis
reduction is not what limits the mismatch between the surrogate and the source
model}. In Sec.~\ref{sec:choices_regressor} we show that the regression is the
actual bottleneck, by comparing the three regressors, TPS, GPR and MLP: TPS and
GPR tie for the lead at low evaluation cost, and the neural network performs
worse.

\subsection{Basis reduction analysis}
\label{sec:choices_basis}

With the representation of Sec.~\ref{sec:surrogate_representation}, each mode
is described by a pair of targets. At matched dataset size, greedy and
principal-component bases give the same held-out mismatch to two digits in the
median, the 90th percentile and the maximum. This holds for SEOBNRv5HM,
IMRPhenomTHM and TEOBResumS (Table~\ref{tab:design}). At the same tolerance the
principal components need 0.4--7\% fewer vectors (573 against 615 for
SEOBNRv5HM), a marginal difference. The reason is that both bases represent
the training set to a squared residual of $10^{-12}$, far below the regression
error ($10^{-8}$--$10^{-2}$): the regressor sets the accuracy, and the basis
only its size.

Downsampling the targets, or subtracting a higher-order post-Newtonian trend
instead of the leading-order one of Eq.~\eqref{eq:phase_residual}, changes
neither. The statement holds \emph{at this tolerance}; greedy and
principal-component bases part ways at looser ones. Given this marginal
difference, we keep the greedy algorithm as the default, because it is more
interpretable: each of its basis vectors is built from an actual training
waveform.

\subsection{Interpolant, Gaussian process, or network}
\label{sec:choices_regressor}

We now compare the three regressors: the radial-basis-function thin-plate
spline (TPS), Gaussian process regression (GPR) and the multilayer-perceptron
(MLP) neural network. The regression, between the basis coefficients of the
targets and the input parameters of Eq.~\eqref{eq:varma_coef}, is the
bottleneck for accuracy.

\begin{figure*}[t]
\centering\includegraphics[width=\textwidth]{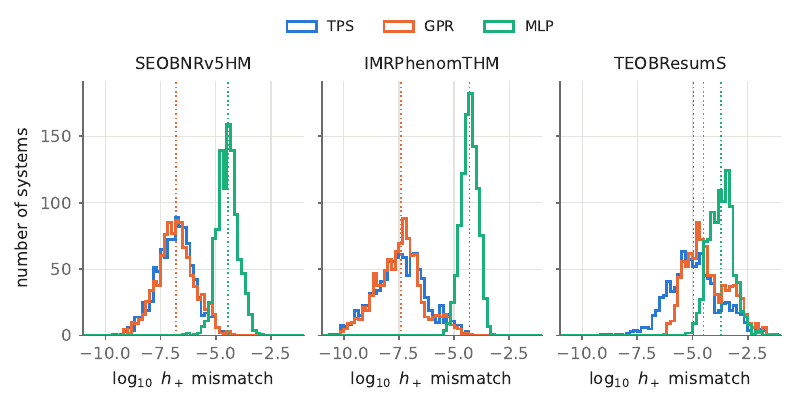}
\caption{$h_+$ mismatch of the three regressors trained on 24\,000 rows, on the
same test set (rows 24\,000+), one panel per source model; dotted lines are the
medians. The thin-plate spline and the Gaussian process coincide except on
TEOBResumS, where the process is erratic; the network is two to three decades
behind on the smooth sources and one decade behind on TEOBResumS.}
\label{fig:histograms}
\end{figure*}

For SEOBNRv5HM, the thin-plate spline and the Gaussian process tie in the
median ($1.5\times10^{-7}$), and the spline has the smaller maximum
($6.2\times10^{-5}$ against $3.2\times10^{-4}$). The default network is 400
times worse. Tuning it, by a random architecture search with successive
halving over width, depth, activation, learning rate, weight decay and batch
size, halves the gap, to 160 times (Table~\ref{tab:regressors6k}). Unlike in
MLGW~\cite{Schmidt2021,Tissino2023,Grimbergen2024}, the same architecture won
for every model: six layers of 256 GELU units, one network per target. The
pattern is the same on IMRPhenomTHM and, with a smaller gap, on TEOBResumS.
Figure~\ref{fig:histograms} compares the $h_+$ mismatch of the three
regressors trained on 24\,000 waveforms: TPS and GPR tie for SEOBNRv5HM and
IMRPhenomTHM, TPS slightly outperforms GPR on TEOBResumS, and the MLP is at
least an order of magnitude worse in all three cases.

The regressors must be compared by the mismatch, not by their error on the
basis coefficients, which is cheaper to compute and is what a network is
trained on, but which weights all targets equally: on IMRPhenomTHM the tuned
network matches the spline's coefficient error (median $9.1\times10^{-7}$
against $9.3\times10^{-7}$) and is 1\,400 times worse in the mismatch. To
second order in the coefficient errors $\delta c$, the phase-maximised
mismatch of the $(2,2)$ mode is
\begin{equation}
  \mathcal M_{22} \simeq \tfrac12\,\delta c^{\mathsf T} G\, \delta c
     + \tfrac12\,\frac{\|\delta A_\perp\|^2}{\|A\|^2},
  \quad
  G_{kl} = \langle e_k e_l\rangle - \langle e_k\rangle\langle e_l\rangle,
  \label{eq:mmmetric}
\end{equation}
with $e_k$ the basis of the phase target, $\langle\cdot\rangle$ the average
weighted by $A_{22}^2$, so that a constant phase error costs nothing and a
drift does, and $\delta A_\perp$ the amplitude error not parallel to $A$.
Equation~\eqref{eq:mmmetric} predicts the exact $(2,2)$ mismatch of every
SEOBNRv5HM build within a factor of two (spline: $7.1\times10^{-8}$ predicted
against $9.5\times10^{-8}$ exact; tuned network: $1.5\times10^{-5}$ against
$2.3\times10^{-5}$), and its amplitude term is 100--1000 times smaller than
its phase term in every build. Target by target, the network's error is
1.1--1.5 times the spline's on the higher modes, but 3.9 and 4.8 times on
$A_{22}$ and $\Phi_{22}$: \emph{the network loses on the drift of the $(2,2)$
phase}, which is what the mismatch measures, and through Eq.~\eqref{eq:coorb}
every higher mode inherits that error, multiplied by $m/2$. A loss weighted by
Eq.~\eqref{eq:mmmetric}, with an architecture searched per target, recovers an
order of magnitude but not the gap (Appendix~\ref{app:mlgw}).

MLGW and its
successors~\cite{Schmidt2021,Tissino2023,Grimbergen2024,FrattaleMascioli2026}
train their networks on considerably larger datasets than the
$\mathcal O(10^4)$ waveforms used here. Whether networks overtake the
interpolant at such sizes is not tested in this work: over the range we cover,
quadrupling $N$ improves the network's median by at most a factor of two (and
not at all on SEOBNRv5HM), no more than it improves the spline's
(Sec.~\ref{sec:choices_data}). The subsection
after that one quantifies the impact of the training-set
size on the cost, where TPS and GPR again perform alike. The MLP, on the other
hand, keeps its evaluation cost fixed as the dataset grows, as expected, since
the cost of a feed-forward network depends only on its architecture.

\begin{table*}[t]
\caption{Held-out $h_+$ mismatch, median / maximum, of the three regressors on
each model's variant training set (about 6\,000 systems; 11\,700 for
SEOBNRv5HM; 300 held out). The tuned network is the best of a
48-configuration search (Appendix~\ref{app:mlpsearch}).}
\label{tab:regressors6k}
\centering\footnotesize
\begin{tabular}{lcccc}
\toprule
model & TPS & GPR & MLP (default) & MLP (tuned) \\
\midrule
SEOBNRv5HM & $1.5\times10^{-7}$ / $6.2\times10^{-5}$ & $1.5\times10^{-7}$ / $3.2\times10^{-4}$ & $6.1\times10^{-5}$ / $3.9\times10^{-3}$ & $2.5\times10^{-5}$ / $6.1\times10^{-4}$ \\
IMRPhenomTHM & $8.8\times10^{-8}$ / $1.1\times10^{-4}$ & $6.5\times10^{-8}$ / $4.5\times10^{-5}$ & $3.7\times10^{-5}$ / $4.6\times10^{-3}$ & $3.5\times10^{-5}$ / $2.3\times10^{-4}$ \\
TEOBResumS & $1.8\times10^{-5}$ / $2.2\times10^{-2}$ & $1.6\times10^{-4}$ / $2.2\times10^{-1}$ & $5.9\times10^{-3}$ / $2.3\times10^{-1}$ & $3.6\times10^{-4}$ / $2.0\times10^{-2}$ \\
\bottomrule
\end{tabular}

\end{table*}

\subsection{Training dataset size and accuracy}
\label{sec:choices_data}

Here we measure the effect of the size of the training set on the accuracy.
Table~\ref{tab:ladder} lists every build of the dataset ladder: the three
regressors trained on 6\,000, 12\,000 and 24\,000 rows of one draw per model,
all evaluated on the same test set (rows 24\,000 onward). The champions, the
24\,000-row thin-plate-spline builds, are listed in Table~\ref{tab:champions}.

\begin{table*}[t]
\caption{The dataset ladder: training sets of 6\,000, 12\,000 and 24\,000
rows of one draw, one test set (rows 24\,000+), $h_+$ mismatch on half B of
the test set. $N$ is the number of training systems kept (TEOBResumS: after
its quality filter).}
\label{tab:ladder}
\centering\footnotesize
\begin{tabular}{llrrcccc}
\toprule
model & regressor & $N$ & $N_\mathrm{coef}$ & median & 90\% & max & $(2,2)$ median \\
\midrule
SEOBNRv5HM & TPS & 6000 & 607 & $2.0\times10^{-7}$ & $3.1\times10^{-6}$ & $1.3\times10^{-4}$ & $1.3\times10^{-7}$ \\
 &  & 12000 & 607 & $1.7\times10^{-7}$ & $2.4\times10^{-6}$ & $9.6\times10^{-5}$ & $1.0\times10^{-7}$ \\
 &  & 24000 & 607 & $1.7\times10^{-7}$ & $1.6\times10^{-6}$ & $4.8\times10^{-5}$ & $1.0\times10^{-7}$ \\
 & GPR & 6000 & 607 & $2.1\times10^{-7}$ & $4.6\times10^{-6}$ & $8.6\times10^{-5}$ & $1.2\times10^{-7}$ \\
 &  & 12000 & 607 & $1.7\times10^{-7}$ & $3.0\times10^{-6}$ & $3.8\times10^{-5}$ & $1.0\times10^{-7}$ \\
 &  & 24000 & 607 & $1.6\times10^{-7}$ & $2.5\times10^{-6}$ & $3.7\times10^{-5}$ & $8.3\times10^{-8}$ \\
 & MLP & 6000 & 607 & $3.4\times10^{-5}$ & $1.3\times10^{-4}$ & $5.6\times10^{-4}$ & $2.9\times10^{-5}$ \\
 &  & 12000 & 607 & $1.0\times10^{-4}$ & $4.5\times10^{-4}$ & $1.3\times10^{-3}$ & $8.2\times10^{-5}$ \\
 &  & 24000 & 607 & $3.4\times10^{-5}$ & $1.5\times10^{-4}$ & $6.7\times10^{-4}$ & $2.9\times10^{-5}$ \\
\midrule
IMRPhenomTHM & TPS & 6000 & 659 & $5.5\times10^{-8}$ & $1.6\times10^{-6}$ & $2.3\times10^{-5}$ & $2.7\times10^{-8}$ \\
 &  & 12000 & 659 & $4.2\times10^{-8}$ & $1.3\times10^{-6}$ & $2.3\times10^{-5}$ & $2.3\times10^{-8}$ \\
 &  & 24000 & 659 & $3.5\times10^{-8}$ & $7.6\times10^{-7}$ & $3.0\times10^{-5}$ & $1.9\times10^{-8}$ \\
 & GPR & 6000 & 659 & $4.1\times10^{-8}$ & $8.3\times10^{-7}$ & $2.4\times10^{-5}$ & $2.0\times10^{-8}$ \\
 &  & 12000 & 659 & $3.4\times10^{-8}$ & $7.1\times10^{-7}$ & $1.7\times10^{-5}$ & $1.7\times10^{-8}$ \\
 &  & 24000 & 659 & $3.4\times10^{-8}$ & $4.6\times10^{-7}$ & $1.6\times10^{-5}$ & $1.6\times10^{-8}$ \\
 & MLP & 6000 & 659 & $7.0\times10^{-5}$ & $2.1\times10^{-4}$ & $7.7\times10^{-4}$ & $6.5\times10^{-5}$ \\
 &  & 12000 & 659 & $5.1\times10^{-5}$ & $1.5\times10^{-4}$ & $4.1\times10^{-4}$ & $5.0\times10^{-5}$ \\
 &  & 24000 & 659 & $4.9\times10^{-5}$ & $1.5\times10^{-4}$ & $4.2\times10^{-4}$ & $4.6\times10^{-5}$ \\
\midrule
TEOBResumS & TPS & 5712 & 1161 & $1.8\times10^{-5}$ & $6.9\times10^{-4}$ & $5.8\times10^{-2}$ & $6.7\times10^{-6}$ \\
 &  & 11378 & 1161 & $1.2\times10^{-5}$ & $7.5\times10^{-4}$ & $5.5\times10^{-2}$ & $5.3\times10^{-6}$ \\
 &  & 22785 & 1161 & $8.9\times10^{-6}$ & $4.7\times10^{-4}$ & $5.5\times10^{-2}$ & $3.8\times10^{-6}$ \\
 & GPR & 5712 & 1161 & $1.4\times10^{-4}$ & $3.9\times10^{-3}$ & $1.7\times10^{-1}$ & $8.7\times10^{-5}$ \\
 &  & 11378 & 1161 & $2.2\times10^{-4}$ & $1.6\times10^{-2}$ & $7.8\times10^{-1}$ & $1.4\times10^{-4}$ \\
 &  & 22785 & 1161 & $2.9\times10^{-5}$ & $1.0\times10^{-3}$ & $5.4\times10^{-2}$ & $1.8\times10^{-5}$ \\
 & MLP & 5712 & 1161 & $3.6\times10^{-4}$ & $1.8\times10^{-3}$ & $5.8\times10^{-2}$ & $2.8\times10^{-4}$ \\
 &  & 11378 & 1161 & $3.4\times10^{-4}$ & $1.5\times10^{-3}$ & $6.4\times10^{-2}$ & $2.6\times10^{-4}$ \\
 &  & 22785 & 1161 & $2.0\times10^{-4}$ & $8.1\times10^{-4}$ & $4.8\times10^{-2}$ & $1.7\times10^{-4}$ \\
\bottomrule
\end{tabular}

\end{table*}

\begin{table}[t]
\caption{The champion of each model: the default pipeline (greedy basis,
thin-plate spline) trained on 24\,000 rows of the draw, reported on half B of
the test set.}
\label{tab:champions}
\centering\footnotesize
\begin{tabular}{@{}lrrccc@{}}
\toprule
model  & $N$ & $N_\mathrm{coef}$ & median & 90\% & max \\
\midrule
SEOBNRv5HM & 24k & 607 & $1.7\times10^{-7}$ & $1.6\times10^{-6}$ & $4.8\times10^{-5}$ \\
IMRPhenomTHM  & 24k & 659 & $3.5\times10^{-8}$ & $7.6\times10^{-7}$ & $3.0\times10^{-5}$ \\
TEOBResumS  & 22.8k & 1161 & $8.9\times10^{-6}$ & $4.7\times10^{-4}$ & $5.5\times10^{-2}$ \\
\bottomrule
\end{tabular}

\end{table}

On SEOBNRv5HM, from 6\,000 to 24\,000 training waveforms the spline's median
goes from $2.0\times10^{-7}$ to $1.7\times10^{-7}$ and its maximum from
$1.3\times10^{-4}$ to $4.8\times10^{-5}$: the median saturates at the model's
own level (Sec.~\ref{sec:fourmodels_seob}), and more data buys the tail. The
network stays at $3$--$10\times10^{-5}$ at every size, without a trend.
Doubling its training steps at 24\,000 does not improve it either: the
validation loss reaches its minimum near 51\,000 steps and rises while the
training loss keeps falling. The network is limited by optimisation.

\subsection{Training dataset size and cost}
\label{sec:choices_data_cost}

This subsection measures how the size of the training set affects the balance
between accuracy and cost.

\begin{figure*}[t]
\centering\includegraphics[width=\textwidth]{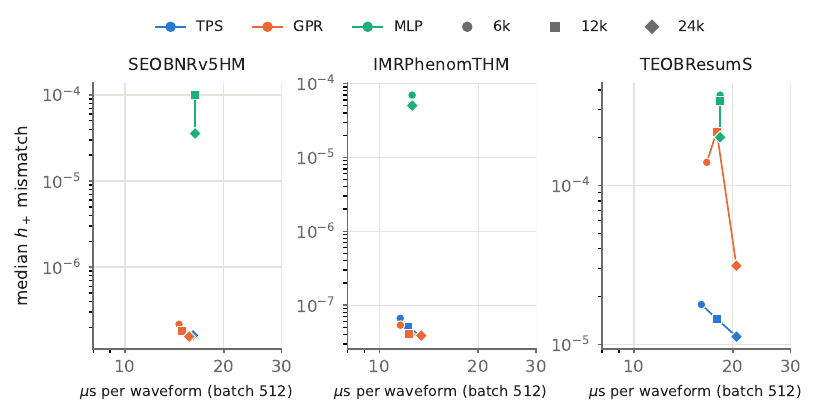}
\caption{Accuracy against cost: median $h_+$ mismatch on the test set against
the GPU cost of all modes per waveform at batch 512 (one A100, double
precision), for 6\,000 (circles), 12\,000 (squares) and 24\,000 (diamonds)
training rows; the cost axis is shared and logarithmic. Every build costs
$12$--$21\,\mu$s; the accuracy spans up to three decades. The network's cost does not depend on $N$.}
\label{fig:ladder}
\end{figure*}

On the dataset ladder, the cost of the network does not change with the size
of the training set (its architecture is fixed; only its weights and biases
change), and its accuracy improves only modestly: from 6\,000 to 24\,000
waveforms its median falls by a factor of 1.4 on IMRPhenomTHM and 1.8 on
TEOBResumS, and shows no trend on SEOBNRv5HM (Table~\ref{tab:ladder}). The
TPS and GPR also improve only slightly, with very similar results
(Fig.~\ref{fig:ladder}).

Overall, the ladder in Fig.~\ref{fig:ladder} shows a clear and robust
advantage for TPS and GPR, which tie in accuracy at a given cost for
SEOBNRv5HM and IMRPhenomTHM. On TEOBResumS, TPS has a clear advantage.

The scope of this conclusion is set by the three-dimensional, aligned-spin
models, by the size of the training set ($\mathcal{O}(10^4)$ waveforms), and
by the search budget above. The result also depends on the source: with a loss
weighted by the mismatch and an architecture searched per target, the network
closes the gap on the roughest model, TEOBResumS, while staying 15--23 times
behind on the two smooth ones. In more dimensions, the cost of the spline
(cubic in the number of centres to build, linear to evaluate) and its coverage
are where networks are expected to win. The network with a mismatch-weighted
loss and a per-target architecture is discussed in Appendix~\ref{app:mlgw}.

\section{Four surrogates}
\label{sec:fourmodels}

\begin{figure}[t]
\centering
\newcommand{\mapfig}[1]{\includegraphics[width=\columnwidth]{figures/fig_map_#1.pdf}}
\mapfig{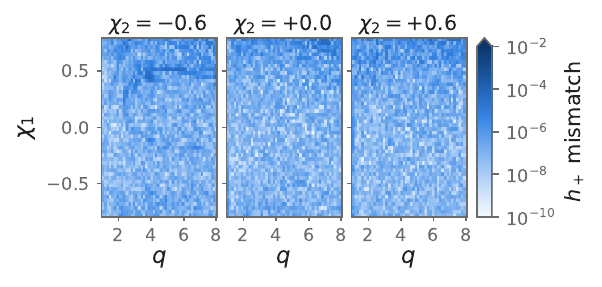}\\[0.4em]
\mapfig{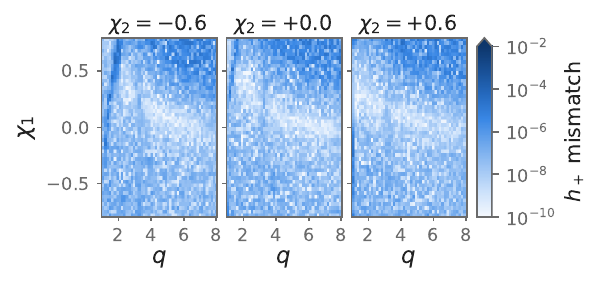}\\[0.4em]
\mapfig{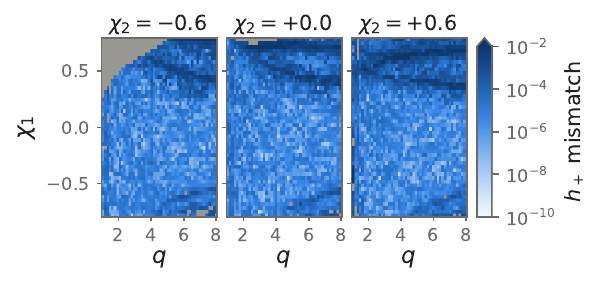}
\caption{The $h_+$ mismatch of each champion against its source model on a $48\times48$ grid in $(q,\chi_1)$ at three values of $\chi_2$ (6912 systems per model), on one colour scale. TEOBResumS systems that fail the model's attachment check are grey. From top to bottom: SEOBNRv5HM, IMRPhenomTHM and TEOBResumS. The control case, NRHybSur3dq8, is in Fig.~\ref{fig:map_nrsur}.}
\label{fig:maps}
\end{figure}

Section~\ref{sec:choices} set the production defaults: the greedy basis for
the reduction, the thin-plate spline for the regression, and 24\,000 training
systems. This pipeline gives the champion of each model
(Table~\ref{tab:champions}), and this section explores their performance.
Figure~\ref{fig:maps} compares the three surrogates with their source models
through the mismatch of $h_+$ across parameter space. Finally,
Sec.~\ref{sec:fourmodels_nrsur} presents the control case, which shows how
well the pipeline can reproduce a model built with the same approach
(NRHybSur3dq8 is itself a surrogate built with the algorithm this framework
uses).


\subsection{SEOBNRv5HM}
\label{sec:fourmodels_seob}

\begin{figure}[t]
\centering\includegraphics[width=\columnwidth]{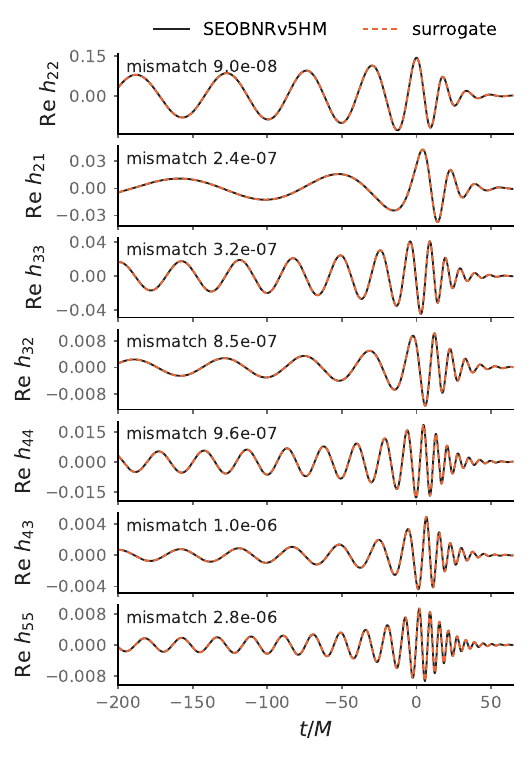}
\caption{One SEOBNRv5HM system, every mode: the model (black) and the
surrogate (dashed), for a system never seen in training ($q=7.97$, $\chi_1=-0.21$, $\chi_2=0.51$),
chosen as the one of 20 fresh draws whose $h_+$ mismatch ($1.4\times10^{-7}$)
is closest to the test-set median. Each panel gives that mode's own mismatch,
with its overall phase maximised.}
\label{fig:modes}
\end{figure}

We start with the flagship model of this work, SEOBNRv5HM. At 24\,000
training waveforms the spline and the Gaussian process tie
(Table~\ref{tab:ladder}): on half B of the test set, their medians are
$1.7\times10^{-7}$ and $1.6\times10^{-7}$, their 90th percentiles
$1.6\times10^{-6}$ and $2.5\times10^{-6}$, and their maxima $4.8\times10^{-5}$
and $3.7\times10^{-5}$. The selection rule would pick the Gaussian process, by
less than 1\% in the half-A median, a tie; we keep the spline, the default and
cheaper to build, so that every champion is the same pipeline.
Figure~\ref{fig:modes} shows, mode by mode, how closely the surrogate follows
the model for one SEOBNRv5HM system.

\begin{figure}[t]
\centering\includegraphics[width=\columnwidth]{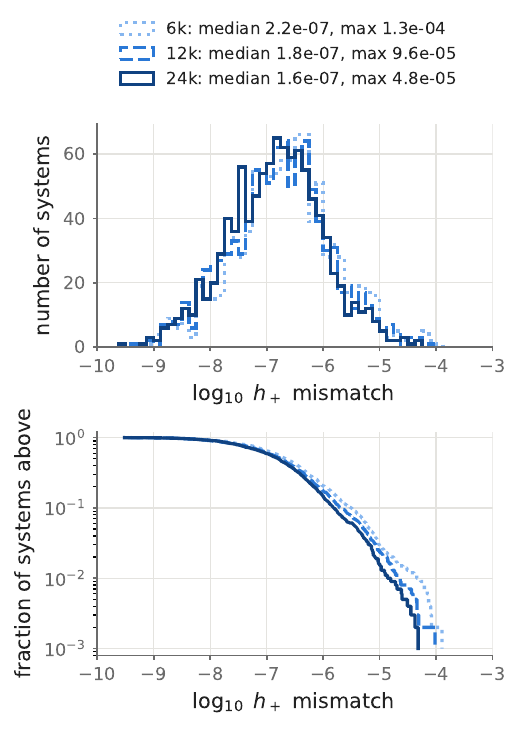}
\caption{SEOBNRv5HM: $h_+$ mismatch of the default pipeline (thin-plate spline)
trained on 6\,000, 12\,000 and 24\,000 waveforms, on the same 1\,000 test
systems. Left: distribution; right: fraction of systems above a given
mismatch. More data mostly shortens the tail.}
\label{fig:seob}
\end{figure}

Figure~\ref{fig:seob} shows the effect of the size of the training set on the
mismatch distribution. As noted in Sec.~\ref{sec:surrogate_basis}, only the
first 1\,500 systems are used to build the reduced bases, so the effect of a
larger training set comes entirely from the regression. More data mostly
shortens the tail, and the three histograms converge at their median, which
sits at the level of the model's own integration tolerance.

Mode by mode, the median mismatch runs from $1.0\times10^{-7}$ for the $(2,2)$
mode to $2.5\times10^{-6}$ for the $(5,5)$ (Fig.~\ref{fig:modes}). The
per-mode maxima of the odd modes reach $0.2$--$0.9$, but only near $q=1$,
$\chi_1=\chi_2$, where those modes vanish and a mismatch normalised by their
own norm is meaningless. The summed signal is unaffected there ($h_+$ maximum
$4.8\times10^{-5}$).

With \code{pySEOBNR}'s default integrator tolerances ($10^{-11}/10^{-12}$)
the model jitters from one parameter point to the next: at $q=2.5$ the
mismatch between neighbouring waveforms stops falling at $1.3\times10^{-6}$,
where smoothness predicts $2.4\times10^{-8}$. At $10^{-13}/10^{-14}$ the
jitter falls by factors of 2 to 260, at no measurable cost in generation
time; in a 5\,700-waveform build this halved the surrogate's median
($7.5\times10^{-7}\to3.7\times10^{-7}$) and shrank the basis from 883 to 607
coefficients, an independent sign that the targets became smoother. All our
SEOBNRv5HM datasets use the tight tolerances.

Over the grid of Fig.~\ref{fig:maps} the champion has a median of
$1.5\times10^{-7}$, a 90th percentile of $1.5\times10^{-6}$ and a maximum of
$7.0\times10^{-5}$, and the map is a speckle without large-scale structure,
which is what an error set by the model's own numerical noise looks like. There
is one exception, visible in the top row of Fig.~\ref{fig:maps}: a sharp line
at $\chi_1\simeq0.51$ for $\chi_2=-0.6$ and $q>3.5$, where the median mismatch
is $1.1\times10^{-5}$, ten times that of the neighbouring rows, almost all of
it in the $(2,2)$ mode. The line comes from SEOBNRv5HM itself and propagates
to the surrogate: it is where the model switches between two ways of attaching
its merger-ringdown. The attachment time is predicted from the remnant's ISCO
and a fit, $t_\mathrm{attach}=t_\mathrm{ISCO}-\Delta t$~\cite{Pompili2023};
when that time falls after the end of the inspiral dynamics, \code{pySEOBNR}
(v0.3.7) attaches at the last point of the dynamics instead. Both branches give
the same time at the switch, so the waveform is continuous, but the attachment
time changes slope there by 13--25\,$M$ per unit $\chi_1$: the map from
parameters to waveform has a kink. For $\chi_2=-0.6$ the clamped branch is an
island, for $q\gtrsim3$ (absent at $q=2$), between a lower edge at
$\chi_1\simeq-0.05$ to $-0.19$ and an upper edge that moves with $q$
($\chi_1=0.448$ at $q=3$, $0.517$ at $q=5$, $0.481$ at $q=7$); at $\chi_2=0$
and $+0.6$ it does not occur in the training box. Along lines of constant $q$
the surrogate's error peaks exactly at the upper edge for $q=3$, 5 and 7
($9\times10^{-6}$, $4.5\times10^{-5}$, $4\times10^{-6}$): a smooth interpolant
cannot follow a kink, and spreads its error over a training spacing on either
side. The map shows it as one line because the edge runs along the grid row
$\chi_1=0.5145$ for $4\lesssim q\lesssim6$. The lower edge has a kink of
similar size but leaves only a trace ($\sim2\times10^{-6}$). Being a logical
switch, it is the same at every integration tolerance. A kink of this kind
also matters for gradient-based samplers run on the model itself.

\begin{figure}[t]
\centering\includegraphics[width=\columnwidth]{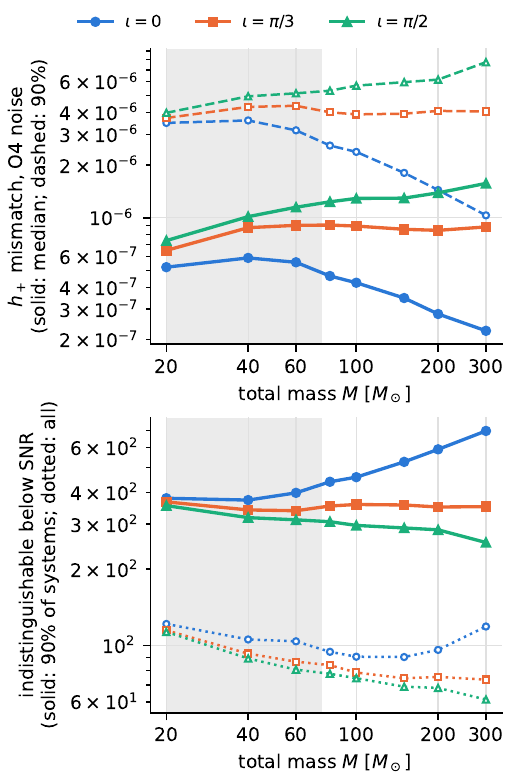}
\caption{Top: $h_+$
mismatch (all modes, maximised over an overall phase), median (solid) and 90th percentile (dashed), against the detector-frame total mass. Bottom: the signal-to-noise ratio below which the surrogate cannot be told apart from the model, $\rho_*=(2\mathcal M)^{-1/2}$~\cite{Lindblom2008}, exceeded by 90\% of the systems (solid) and by all of them (dotted). In the grey band the $(2,2)$ mode of some systems starts above 20\,Hz (Sec.~\ref{sec:surrogate_representation}).}
\label{fig:mismatch_psd}
\end{figure}

All mismatches so far use a flat noise spectrum, which makes them independent
of the total mass. With a detector's spectrum, the same comparison weights the
merger, where the surrogate's error sits, and depends on the mass and the
inclination. Figure~\ref{fig:mismatch_psd} shows the mismatch between the
SEOBNRv5HM surrogate and the model with the noise of the fourth observing run
(the LIGO O4 high-sensitivity curve, \code{aLIGO\_O4\_high} in \code{bilby}, publicly available as \code{aligo\_O4high.txt} in Ref.~\cite{LVK:T2000012},
$f\ge20$\,Hz), for total masses of 80--300\,$M_\odot$, on the 500 systems of
half B of the test set, at three inclinations. The median $h_+$ mismatch is
$2$--$5\times10^{-7}$ face-on, $9\times10^{-7}$ at $\iota=\pi/3$ and
$1.2$--$1.6\times10^{-6}$ edge-on, two to five times the flat-noise value. The
90th percentile is $1$--$8\times10^{-6}$ and the largest mismatch is
$1.3\times10^{-4}$. A surrogate is indistinguishable from its source at
signal-to-noise ratio $\rho$ when $\mathcal M<D/(2\rho^2)$~\cite{Lindblom2008},
with $D$ of order the number of parameters; with the conservative $D=1$, the
SEOBNRv5HM surrogate's error is invisible below $\rho\approx250$ for 90\% of
the systems at every inclination and mass, and below $\rho\approx60$ for every
system.

\subsection{IMRPhenomTHM}
\label{sec:fourmodels_thm}

For IMRPhenomTHM, as for the other models, the thin-plate spline at 24\,000
waveforms is the champion: median $3.5\times10^{-8}$, maximum
$3.0\times10^{-5}$. The Gaussian process ties, with a smaller maximum
($1.6\times10^{-5}$). The worst test systems are the same for the spline and
the Gaussian process at every training size: near-equal masses with
anti-aligned spins ($q=1.03$--$1.81$, $\chi_1\simeq-\chi_2$). Their $(2,2)$
mode is still accurate, with a mismatch of $10^{-10}$--$10^{-7}$; the error is
in the odd modes, whose amplitude there is $0.4$--$7\%$ of the $(2,2)$'s.
IMRPhenomTHM is already fast, since it is written in closed form, and a recent
JAX implementation, \code{phentax}~\cite{Santini:2026yyq}, also made it
differentiable and batched on GPUs. We build its surrogate to widen the tests of the
framework: it is a smooth source that is not itself a surrogate, and the
pipeline reaches $3.5\times10^{-8}$ on it with no special handling. This is
what allows SEOBNRv5HM's level, five times higher, to be attributed to
SEOBNRv5HM rather than to the method.

\subsection{TEOBResumS}
\label{sec:fourmodels_teob}

TEOBResumS gives the least accurate surrogate of the framework. With the same
champion configuration, 24\,000 training systems and a thin-plate spline, its
mismatches are well above those of the other models: the median is
$8.9\times10^{-6}$. The Gaussian process is erratic here (median
$2.2\times10^{-4}$, maximum $0.78$), its evidence-fitted noise level smoothing
over the model's real structure. The maximum, $\simeq5\times10^{-2}$, is the
same for every regressor at every training size, and is set by the same few
systems: 12 of 942 exceed $10^{-2}$, all with $q>4$ and $\chi_1>0.65$, and in
all of them the $(2,2)$ mode is reproduced (its part of the mismatch is
$10^{-7}$--$10^{-4}$) and the error is in the higher modes.

The cause of this lower accuracy is the model itself. At
$(q,\chi_1,\chi_2)=(7.8,0.75,-0.7)$ the $(5,5)$ mode changes by 70--200\% of
its peak between integrator tolerances of $10^{-12}$ and $10^{-15}$, without
converging; at $(1.05,0.7,0.7)$ the $(2,2)$ merger-ringdown jumps by 8\%
between two branches as the tolerance changes; and the default-tolerance
waveforms differ from the $10^{-14}$ ones by up to 13\% of the peak. A newer
release does not change this: TEOBResumS-GIOTTO 4.4.2 reproduces 4.4.1 bit for
bit, and TEOBResumS-Dal\'i 1.1.2~\cite{Nagar2024Dali}, whose $(2,2)$ mode is
smooth where GIOTTO's jumps, gives the same surrogate accuracy on a matched
3\,300-system test (median $1.9\times10^{-5}$ against $1.5\times10^{-5}$),
because its higher modes are rougher (twice as many systems fail the quality
filter, and the basis has 72\% more coefficients). A surrogate reproduces its
model, including where the model is not smooth in its parameters, and so also
exposes it.

\subsection{The control case: NRHybSur3dq8, a surrogate of a surrogate}
\label{sec:fourmodels_nrsur}

\emph{Why emulate a model that is already a reduced-order model?}
NRHybSur3dq8~\cite{Varma2019NRHyb} is built with the same approach as this
framework, a reduced basis and parametric fits, so what follows is a surrogate
of a surrogate. It earns its place for two reasons. It is a \emph{control with
a known answer}: built the same way, it should be reproduced almost exactly,
so a failure here would indict the pipeline rather than the model. And it
\emph{anchors the accuracy claim} of Sec.~\ref{sec:fourmodels_summary}: a floor
set by the source model can only be demonstrated with a source smooth enough
to expose the pipeline, were the pipeline the limit. The model is already
\emph{differentiable and batched on a GPU} in its JAX implementation,
\code{JaxNRSur}~\cite{JaxNRSur}. In this framework it also shares the interface
of the other three: all seven modes in 18\,$\mu$s per waveform at batch
1\,024 on one A100 (Sec.~\ref{sec:cost}).

\begin{figure}[t]
\centering\includegraphics[width=\columnwidth]{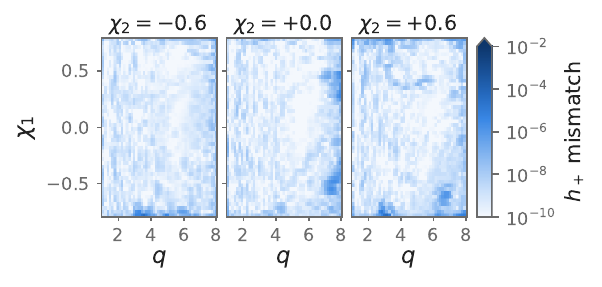}
\caption{The control case: held-out $h_+$ mismatch of the NRHybSur3dq8
champion (thin-plate spline, 24\,000 training waveforms) on the grid and colour
scale of Fig.~\ref{fig:maps}. The largest errors sit on the edges of the
training box.}
\label{fig:map_nrsur}
\end{figure}

With the default pipeline and 24\,000 training waveforms, the mismatch
reaches a median of $5.4\times10^{-10}$, a 90th percentile of
$1.1\times10^{-8}$ and a maximum of $8.0\times10^{-6}$ on half B of the test
set ($6.0\times10^{-10}$, $1.2\times10^{-8}$ and $3.8\times10^{-5}$ on the
6\,912-point grid of Fig.~\ref{fig:map_nrsur}). It is also the one model still
far from converged in the training-set size: from 6\,000 to 24\,000 waveforms
the median falls thirteen-fold and the 90th percentile sixteen-fold, roughly as
$N^{-1.8}$, whereas SEOBNRv5HM, limited by its own floor, gains a factor of
1.2 in the median and 2 in the 90th percentile. A smooth source with no
numerical noise keeps paying for more data.

For this surrogate, switching the regressor still pays: at 24\,000 waveforms
the Gaussian process halves the median, to $2.7\times10^{-10}$, and the
maximum, to $4.1\times10^{-6}$. At 6\,000 waveforms the gap was sixteen-fold;
the spline closes most of it with data, while the Gaussian process stops
improving in the median after 12\,000 (spline: $7.1\times10^{-9}$,
$2.1\times10^{-9}$, $5.4\times10^{-10}$; Gaussian process:
$4.3\times10^{-10}$, $2.7\times10^{-10}$, $2.7\times10^{-10}$ at 6\,000,
12\,000 and 24\,000). In the $(2,2)$ mode alone the spline at 24\,000 is
already the better of the two ($8.4\times10^{-11}$ against
$2.1\times10^{-10}$), so what remains of the gap is in the higher modes. We
keep the spline as the champion, for one pipeline across the paper, and report
the Gaussian process as what the modular design buys when the regressor
matches the source.

Three properties of the source line up with the pipeline, and only for this
model do all three hold.
\begin{enumerate}
\item \emph{The same representation.} NRHybSur3dq8 models each mode in the co-orbital frame on a reduced basis, the representation of Sec.~\ref{sec:surrogate_representation}, so the target functions we fit are, up to the change of basis, the functions it fitted.
\item \emph{The same coordinates.} The regression runs in $(\ln q, \hat\chi, \chi_a)$, the fit coordinates NRHybSur3dq8 introduced (Eqs.~4--5 of Ref.~\cite{Varma2019NRHyb}), in which its coefficients were chosen to be smoother.
\item \emph{The same function class.} NRHybSur3dq8's parametric fits are Gaussian-process regressions over those coordinates. The map from parameters to its coefficients is therefore, by construction, a smooth kernel expansion: the class a Gaussian process with a stationary kernel represents best, and one that a thin-plate spline, whose kernel is fixed and not adapted to length scales, approximates less well.
\end{enumerate}
In addition, the source has no numerical noise: no ODE integration tolerance,
which sets SEOBNRv5HM's floor, and no merger-ringdown attachment that varies
discontinuously with the parameters, which sets TEOBResumS's. The surrogate is
relearning a function of the class it was built from, in the coordinates it
was built in. This is the ceiling of the method, not evidence that it
generalises: the other three models show what happens when the source is built
differently.

The remaining structure in the map (Fig.~\ref{fig:map_nrsur}) sits on the
boundary of the training box: the largest mismatches ($1$--$4\times10^{-5}$)
are at $\chi_1=-0.78$, the lowest spin sampled, for $q\simeq3$--$3.5$ and
$\chi_2=\pm0.6$, and at the $q\simeq8$ edge; in the interior the median is
$5.1\times10^{-10}$ and the maximum $1.1\times10^{-5}$. Errors concentrated at
the boundary are what an interpolant with one-sided support produces, and they
shrink with $N$ (the map maximum was $1.2\times10^{-4}$ at 5\,700 waveforms).

\subsection{The accuracy follows how the model is built}
\label{sec:fourmodels_summary}

The main result of this section is that the accuracy follows how the model is
built. With the same pipeline and the same defaults throughout, the accuracy
of the surrogate is set by how its source is constructed
(Table~\ref{tab:champions}): closed-form fits ($3.5\times10^{-8}$), an ODE
with an attached merger-ringdown ($1.7\times10^{-7}$), and an ODE whose
attachment is not continuous in the parameters ($8.9\times10^{-6}$). The
control case (Sec.~\ref{sec:fourmodels_nrsur}), whose coefficients are
themselves Gaussian-process fits, extends the sequence to $5.4\times10^{-10}$:
four decades, monotonic in how smooth the source is by construction. A
surrogate cannot be smoother than its source, and where the source is rough,
the map of the surrogate's error shows it. The attachment switch of SEOBNRv5HM
and the failing attachments of TEOBResumS were both found this way.

\section{Surrogate timings}
\label{sec:cost}

\begin{figure*}[t]
\centering\includegraphics[width=0.9\textwidth]{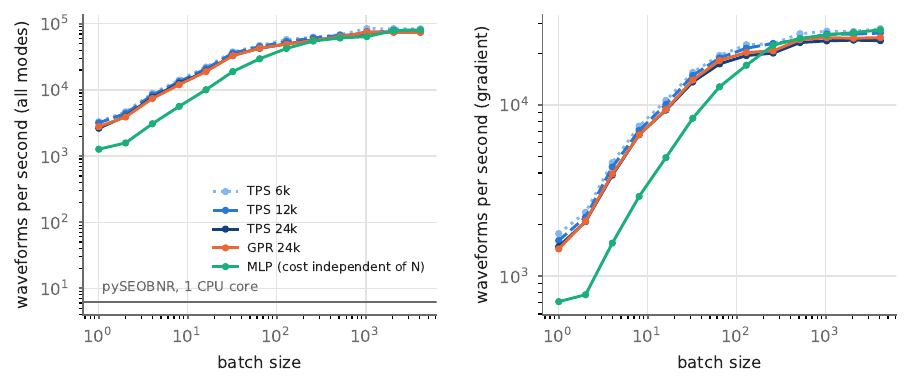}
\caption{SEOBNRv5HM surrogates on one A100: waveforms per second against batch size, all seven modes (left) and their gradient (right). Thin-plate spline at 6\,000, 12\,000 and 24\,000 centres, Gaussian process at 24\,000, tuned network. Horizontal line: \code{pySEOBNR} on one CPU core.}
\label{fig:timing}
\end{figure*}

This section reports the execution time of the production surrogates for
several batch sizes, on a single Nvidia A100 in double precision (float64).
The SEOBNRv5HM thin-plate spline at 24\,000 centres evaluates all seven modes
in $379\,\mu$s for a single system, against $787\,\mu$s for the tuned network;
at batch 16 the costs are $52$ and $99\,\mu$s per system, and at batch 64,
$23$ and $34\,\mu$s (Fig.~\ref{fig:timing}). The other models follow the same
pattern: at batch 1 the network costs 1.7--2.1 times the spline
(Table~\ref{tab:timing}). The network's advantage in principle, a cost
independent of the training-set size, does not pay at these sizes: its dense
layers cost more than a kernel sum over 24\,000 centres at small and moderate
batches, where a sampler spends its time. At batches of 1\,024 and above every
regressor reaches the same $11$--$18\,\mu$s per system for all modes, and the
network is level with the spline or slightly ahead (IMRPhenomTHM: $10.7$
against $12.8\,\mu$s), because the cost is then the reconstruction of the
modes from the coefficients (a basis product and a phase), which the
regressors share; for SEOBNRv5HM the coefficients themselves take
$2.4\,\mu$s (spline, 24\,000 centres), $1.3\,\mu$s (network) and $0.5\,\mu$s
(spline, 6\,000 centres). The Gaussian process, a kernel sum of the same size,
costs the same as the spline at every batch. Quadrupling the training set from
6\,000 to 24\,000 costs 12\% more at large batches for the modes and 17\% for
their gradient. The gradient costs 2.2--3.2 times the modes.

\begin{table*}[t]
\caption{Evaluation cost on one A100 (double precision, after JIT compilation), in microseconds per system at batch sizes 1, 64 and 1\,024: all modes of the champion (thin-plate spline at 24\,000 centres), the gradient of a scalar of the modes with respect to $(q,\chi_1,\chi_2)$, and all modes from the tuned network for contrast; last column, the source model's own call on one CPU
core, without our alignment and resampling.}
\label{tab:timing}
\centering\footnotesize
\begin{tabular}{lrrrrrrr}
\toprule
 & \multicolumn{4}{c}{spline, 24\,000 centres ($\mu$s per system)} & \multicolumn{2}{c}{network ($\mu$s)} & source \\
\cmidrule(lr){2-5}\cmidrule(lr){6-7}
model & modes, 1 & modes, 64 & modes, 1024 & gradient, 1024 & modes, 1 & modes, 1024 & (ms, 1 core) \\
\midrule
SEOBNRv5HM & 379 & 23.4 & 13.3 & 42.2 & 787 & 15.6 & 159 \\
IMRPhenomTHM & 369 & 19.2 & 12.8 & 28.4 & 627 & 10.7 & 63 \\
TEOBResumS & 490 & 31.3 & 17.4 & 48.4 & 847 & 17.5 & 169 \\
NRHybSur3dq8 & 568 & 29.0 & 17.6 & 49.8 & -- & -- & 54 \\
\bottomrule
\end{tabular}

\end{table*}

Compared with the source models on CPU, a batch of 1\,024 full multi-mode
surrogate waveforms returns a waveform $1.2\times10^4$ times faster than the
model's own call on one CPU core for SEOBNRv5HM, $9.7\times10^3$ times for
TEOBResumS, $4.9\times10^3$ for IMRPhenomTHM and $3.1\times10^3$ for
NRHybSur3dq8. These numbers compare different hardware and measure the cost of
producing a template; they are not like-for-like speed-ups. The ordering
follows the cost of the source, while the surrogate's cost is nearly the same
for all four.

With the waveform in hand, the likelihood of Sec.~\ref{sec:surrogate_likelihood}
with the seven-mode SEOBNRv5HM surrogate costs $17\,\mu$s per evaluation on one
A100 in double precision, at a batch of 250, the batch the sampler evaluates
(Sec.~\ref{sec:pe_setup}). This time includes the surrogate evaluation
(regression coefficients times basis vectors), the resampling of the modes
onto the data's time grid, one FFT of the summed modes, and the projection of
the polarisations onto the antenna patterns. Inside the same \code{jim}
likelihood, on the same data and A100, the seven-mode SEOBNRv5HM surrogate
costs 17.2 and 18.9\,$\mu$s per likelihood at batches of 250 and 512, against
21.8 and 19.8\,$\mu$s for \code{ripple}'s IMRPhenomXHM, and 22.5 against
47.7\,$\mu$s at batch 64 (526 against 1\,888\,$\mu$s for a single call).
\code{ripple}'s IMRPhenomXAS, a closed form for the $(2,2)$ mode alone, costs
6\,$\mu$s at large batches. An effective-one-body model with seven modes thus
costs what the fastest phenomenological higher-mode model does.

Building the SEOBNRv5HM champion takes 19 minutes on one A100 machine: 407\,s
for the greedy bases (from 1\,500 systems), 633\,s to project all 24\,000
training waveforms on them, and 73\,s for the thin-plate spline, a dense
$24\,000\times24\,000$ solve. The training data cost more: one SEOBNRv5HM
waveform at the tight integrator tolerances of Sec.~\ref{sec:validation} takes
about 0.7\,s on one CPU core, so the 25\,000-system dataset takes about five
CPU-hours, once per model. This stage is carried out only once, on CPUs,
before any inference.

\section{Parameter estimation with the SEOBNRv5HM surrogate}
\label{sec:pe}

In this section we assess the SEOBNRv5HM surrogate in full Bayesian parameter
estimation~\cite{Veitch2015,Ashton2019,Thrane:2018qnx}. In the first
application, a signal generated with the original SEOBNRv5HM model is injected
into synthetic detector noise coloured by the PSD. The data are analysed both
with the SEOBNRv5HM surrogate in our pipeline and with the original model in
\code{bilby}~\cite{Ashton2019}. The \code{bilby} run uses the widely used
\code{dynesty} sampler~\cite{Speagle2020} on 16 CPU cores, while our run uses
nested slice sampling (NSS)~\cite{Skilling2006,Handley2015,Blackjax}, which is
fully compatible with JAX, entirely on a single Nvidia A100 GPU. The posteriors
of the two runs agree well, as measured by the Jensen--Shannon divergence and
by the evidence (which we compute over 50 random seeds). The major difference
between the two runs, and the central motivation for this framework, is the
run time: \code{bilby} took 177 hours on 16 CPU cores, our run about
3 minutes on a single GPU.

To widen the demonstration, we test our surrogate and likelihood with other
samplers as well. The posteriors agree well across all of them, from the
original model with \code{bilby} and \code{dynesty} to the GPU runs with our
surrogate and nested slice sampling (from \code{blackjax} and from
\code{jim}~\cite{Wong2023}) and \code{jim}'s \code{flowMC}~\cite{Wong2023}.

We then run an injection campaign: the same analysis for 100 random signals
injected with the original model into detector noise, each analysed with our
surrogate, likelihood and nested slice sampling on a single A100. The
resulting PP plot shows that the full pipeline, from the surrogate likelihood
to the nested sampler, is well calibrated.

Finally, we analyse GW150914~\cite{LIGOScientific:2016aoc} with our surrogate,
likelihood and nested slice sampling on a single A100, compare the posteriors
with a \code{bilby} (\code{dynesty}) run with the original SEOBNRv5HM model,
and report the speed-up of the full parameter estimation.

\subsection{Setup and checks}
\label{sec:pe_setup}

\subsubsection{Priors}\label{sec:pe_setup_priors}
For aligned-spin waveform models, eleven parameters are sampled: the
detector-frame total mass $M$, the mass ratio $q$, the two aligned spins
$\chi_{1,2}$, the luminosity distance $d_L$, $\cos\iota$, the polarisation
angle $\psi$, the sky position $(\alpha,\sin\delta)$, the geocentric time
$t_c$ and the coalescence phase $\phi_c$. We use the likelihood of
Sec.~\ref{sec:surrogate_likelihood} and the SEOBNRv5HM production surrogate.
The priors are uniform in $M$, $q\in[1,8]$, $\chi_{1,2}\in[-0.8,0.8]$,
$\cos\iota$, $\psi\in[0,\pi)$, $\alpha$, $\sin\delta$ and
$\phi_c\in[0,2\pi)$, uniform in volume for $d_L\in[100,3000]$\,Mpc, and
uniform in $t_c$ within $\pm0.05$\,s. The data are analysed from
$f_\mathrm{low}=20$\,Hz to $1$\,kHz. At that $f_\mathrm{low}$ the templates
contain the whole band of the $(2,2)$ mode for every system above
$75\,M_\odot$ (Sec.~\ref{sec:surrogate_representation}); the injection
($M=120\,M_\odot$) is well inside. For GW150914, whose posterior lies at
$M\simeq71\,M_\odot$ and $q\simeq1.2$, the $(2,2)$ mode starts at 14\,Hz (at
most 16\,Hz over all posterior samples), so the band is covered wherever the
posterior has support, although the prior extends to $55\,M_\odot$; the
$m\ge3$ modes start above 20\,Hz (the $(3,3)$ at about 21\,Hz), as in the
reference analysis, where the waveform starts with its $(2,2)$ mode at
$f_\mathrm{low}$ and the $(3,3)$ at $1.5f_\mathrm{low}$.

\subsubsection{Sampler}\label{sec:pe_setup_sampler}
By default we sample the posterior with nested slice
sampling~\cite{Skilling2006,Handley2015} in \code{blackjax}~\cite{Blackjax}:
1\,000 live points drawn from the prior, 250 replaced per iteration, and 40
inner slice steps unless stated otherwise. The surrogates are not tied to this
sampler. A \code{jim} adapter (\code{romjax.jim}) exposes any of them as a
frequency-domain waveform of \code{ripple}~\cite{Edwards2023}, the interface
through which \code{jim}~\cite{Wong2023} evaluates its likelihoods: it returns
the two polarisations of
Eqs.~\eqref{eq:polarisations}--\eqref{eq:onefft} for \code{jim}'s parameters
(chirp mass, symmetric mass ratio, aligned spins, distance, phase and
inclination). On the injection below, \code{jim}'s
\code{TransientLikelihoodFD} (\code{jimgw}~0.6.1) with the SEOBNRv5HM surrogate
agrees with our likelihood to $1\times10^{-5}$\,nats rms ($5\times10^{-5}$ at
most) over 93 evaluations spanning $\ln\mathcal L\in[-3292,333]$, and its
gradient with respect to every parameter is finite, so \code{jim}'s
gradient-based samplers can use it as they use \code{ripple}'s
phenomenological models.

\subsubsection{Likelihood}\label{sec:pe_setup_likelihood}

All our runs with the surrogate use the likelihood of
Sec.~\ref{sec:surrogate_likelihood}, which rebuilds the modes from the
targets, sums them in the time domain, and projects the resulting
polarisations onto the antenna patterns. To test this likelihood on its own,
we handed \code{bilby}'s~\cite{Ashton2019} \code{GravitationalWaveTransient}
the surrogate's polarisations (the modes summed in the time domain with LAL's
spin-weighted harmonics and transformed once) and let it do the projection,
the noise weighting, the inner products and the time shifts. Over 108
evaluations spanning $\ln\mathcal L\in[-3276,247]$ the two agree to
$0.002$\,nats rms ($0.016$ at most), and our harmonics agree with LAL's to
$2\times10^{-16}$. Both sides use the same waveform, so this tests the
assembly of Eqs.~\eqref{eq:whittle}--\eqref{eq:template}; the waveform itself
is tested in Sec.~\ref{sec:fourmodels} and, in inference, below.

\subsection{An injection, against bilby}
\label{sec:pe_injection}

In \code{bilby}, we injected a SEOBNRv5HM signal (LAL, all seven modes) into
Gaussian noise in H1, L1 and V1, coloured by \code{bilby}'s default PSDs, at
network SNR 25, with O4 sensitivities, at network SNR 25
($M=120\,M_\odot$, $q=2.5$, $\chi_1=0.4$, $\chi_2=-0.2$), and analysed it with
the same model and the same prior bounds using \code{dynesty}~\cite{Speagle2020}
(1\,000 live points, acceptance walk). The PSD of H1 and L1 is the LIGO O4 high-sensitivity curve~\cite{LVK:T2000012} of Fig.~\ref{fig:mismatch_psd}; that of V1 is the Advanced Virgo design curve optimised for binary neutron stars (\code{AdV} in \code{bilby})~\cite{KAGRA:2013rdx}, publicly available as
\code{fig1\_adv\_sensitivity.txt} in Ref.~\cite{LVK:P1200087}. We analyze the same data, exported from
\code{bilby}, with our SEOBNRv5HM production surrogate and likelihood, for three
sampler seeds; the figure and the table show one of them (seed 6), and the
other two give the same picture (every divergence below $0.010$\,bit).
The two codes define $t_c$ differently: ours is the arrival of the peak of
$|h_{22}|$, \code{bilby}'s (\code{pySEOBNR}'s $t=0$) that of the peak of the
summed mode amplitude $\sum_{\ell m}|h_{\ell m}|^2$, which the higher modes
make later.

\begin{figure*}[p]
\centering\includegraphics[width=\textwidth]{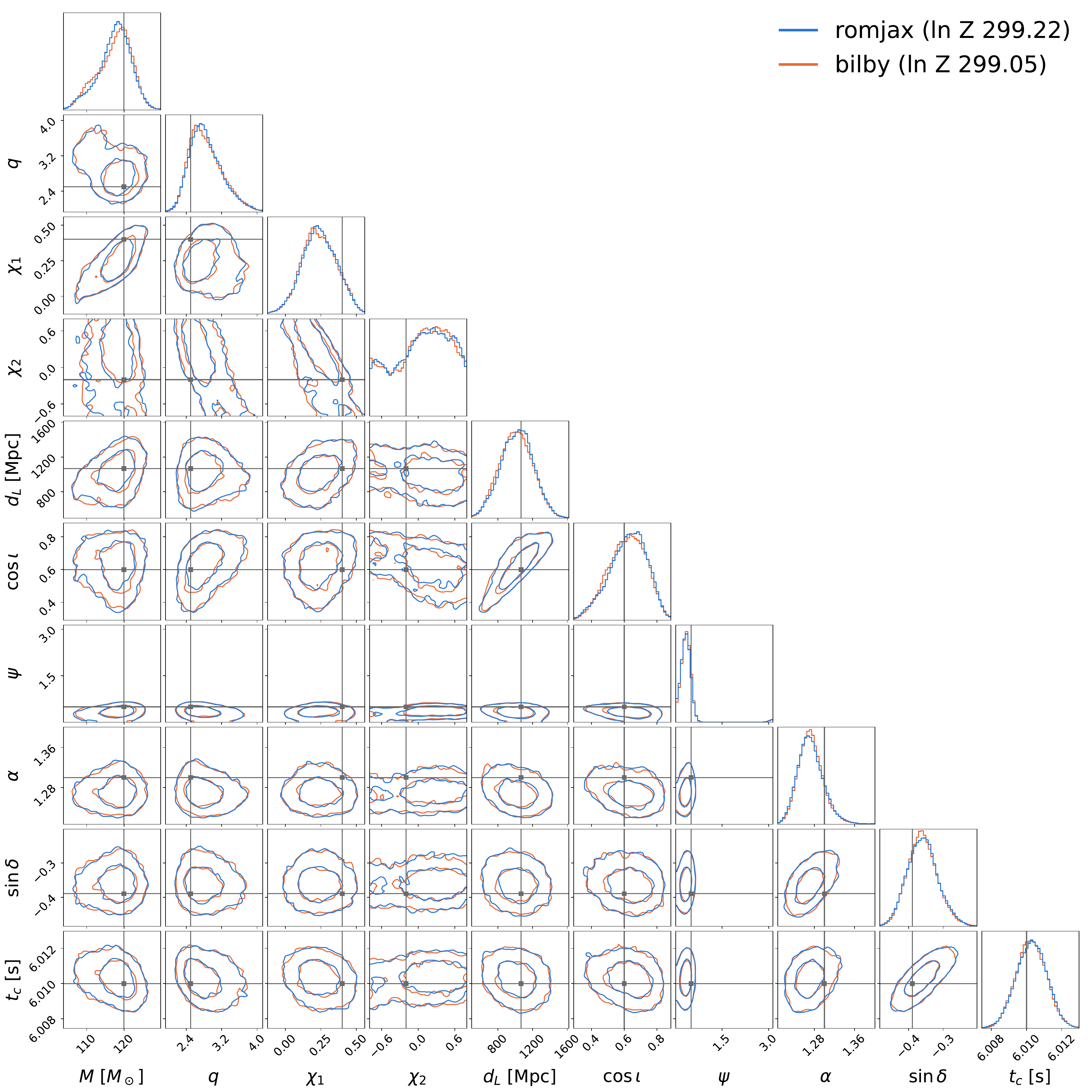}
\caption{Posteriors for a SEOBNRv5HM injection at network SNR 25 in H1, L1 and V1: the surrogate with nested slice sampling (blue) and \code{bilby} with
SEOBNRv5HM and \code{dynesty} (orange), on the same data; contours at 50\% and
90\%, grey lines at the injected values. Our $t_c$ is converted to
\code{bilby}'s definition (the peak of the summed modes rather than of $|h_{22}|$) sample by sample (see text).}
\label{fig:pe_injection}
\end{figure*}

The delay depends on the source, from $0.06\,M$ for equal masses without spins
to $1.2\,M$ at $q=5$. We compute it for each posterior sample from the
surrogate's own modes ($0.61\,M$, or $0.36$\,ms, at the median, with 90\% of
samples between $0.27$ and $0.46$\,ms) and shift our $t_c$ to \code{bilby}'s
definition. Before the shift, the two $t_c$ posteriors differ by a pure offset
of $0.3$\,ms with identical widths (divergence $0.031$\,bit); after it they
agree ($0.003$\,bit). Figure~\ref{fig:pe_injection} overlays the two
posteriors, and Table~\ref{tab:pe_injection} compares them parameter by
parameter with the Jensen--Shannon divergence. For all shared parameters the
divergence between the two posteriors is at the sampling floor, i.e., the
divergence between two random halves of the same posterior. The evidences
agree as well: $\ln\mathcal Z=299.22$ against $299.05\pm0.21$ ($299.16\pm0.09$
over the three seeds).

Both pipelines sample the same eleven parameters, $\phi_c$ included (we did
not enable \code{bilby}'s distance and time marginalisations), so the
remaining differences in cost are the sampler and the hardware: \code{bilby}
ran on 16 CPU cores for 177\,h, while our run took 3\,min on one GPU. The
comparison that depends on neither is the cost of one likelihood: 143\,ms of
CPU time for \code{bilby} calling SEOBNRv5HM, measured over the run, against
$17\,\mu$s for the surrogate on the GPU.

\begin{table}[t]
\caption{The injection of Fig.~\ref{fig:pe_injection}: posterior medians and 90\% intervals from the surrogate and from \code{bilby}, and the Jensen--Shannon divergence between the two marginals against its sampling floor (the divergence between random halves of each posterior). Our $t_c$ is converted to \code{bilby}'s definition, as in the figure.}
\label{tab:pe_injection}
\centering\footnotesize
\begin{tabular}{lrccrr}
\toprule
parameter & truth & romjax & bilby & JS [$10^{-3}$ bit] & floor \\
\midrule
$M$ [$M_\odot$] & 120.00 & $117.9^{+6.1}_{-8.7}$ & $118.1^{+5.9}_{-9.0}$ & 6.2 & 3.8 \\
$q$ & 2.50 & $2.81^{+0.74}_{-0.48}$ & $2.80^{+0.76}_{-0.46}$ & 4.3 & 4.3 \\
$\chi_1$ & 0.40 & $0.24^{+0.20}_{-0.20}$ & $0.23^{+0.21}_{-0.19}$ & 3.5 & 5.0 \\
$\chi_2$ & -0.20 & $0.11^{+0.60}_{-0.81}$ & $0.11^{+0.59}_{-0.82}$ & 4.0 & 4.5 \\
$d_L$ [Mpc] & 1066.74 & $1025^{+296}_{-318}$ & $1009^{+308}_{-304}$ & 4.2 & 5.6 \\
$\cos\iota$ & 0.60 & $0.63^{+0.16}_{-0.21}$ & $0.62^{+0.17}_{-0.20}$ & 5.7 & 4.9 \\
$\psi$ & 0.50 & $0.33^{+0.21}_{-0.23}$ & $0.34^{+0.20}_{-0.22}$ & 2.2 & 1.2 \\
$\alpha$ & 1.30 & $1.27^{+0.05}_{-0.04}$ & $1.27^{+0.05}_{-0.03}$ & 4.1 & 4.2 \\
$\sin\delta$ & -0.39 & $-0.36^{+0.08}_{-0.07}$ & $-0.36^{+0.08}_{-0.07}$ & 4.6 & 5.8 \\
$t_c - t_\mathrm{ref}$ [ms] & 10.00 & $10.30^{+1.37}_{-1.45}$ & $10.26^{+1.42}_{-1.37}$ & 3.4 & 4.9 \\
\bottomrule
\end{tabular}

\end{table}

\begin{figure}[t]
\centering\includegraphics[width=\columnwidth]{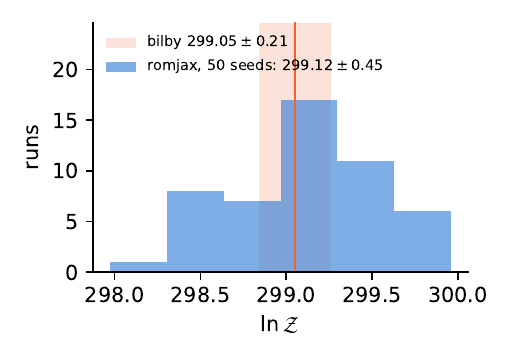}
\caption{Evidence of the injection of Fig.~\ref{fig:pe_injection} over 50 seeds of nested slice sampling with the SEOBNRv5HM surrogate and $\phi_c$ sampled, against \code{dynesty}'s single run and its self-reported error (shaded).}
\label{fig:evidence_seeds}
\end{figure}

As a further test, we computed the evidence of the same injection over 50
sampler seeds: $\ln\mathcal Z=299.12\pm0.45$ (mean and standard deviation;
Fig.~\ref{fig:evidence_seeds}). The mean agrees with \code{dynesty}'s
$299.05\pm0.21$ to within its own standard error, $0.06$.

The agreement with \code{bilby} tests the whole pipeline, but it does not
separate the surrogate's error from the sampler's. A direct test needs no
further sampling: at 2\,000 posterior samples drawn with the surrogate, we
recompute the likelihood with SEOBNRv5HM itself and reweight each sample by
$w=\mathcal L_\mathrm{model}/\mathcal L_\mathrm{surrogate}$, which turns them
into samples of the model's posterior~\cite{Payne:2019wmy}. If the surrogate's
error were visible, the weights would be uneven, the medians would move, and
$\ln\langle w\rangle=\ln\mathcal Z_\mathrm{model}-\ln\mathcal
Z_\mathrm{surrogate}$ would depart from zero. We did this for this injection
and for two harder ones made with SEOBNRv5HM on the same network, sky position
and orientation: the same source at SNR 100, and a source on the attachment
switch of Sec.~\ref{sec:fourmodels_seob} ($q=5$, $\chi_1=0.517$,
$\chi_2=-0.6$, $M=120\,M_\odot$) at SNR 25. In all three, the efficiency of
the weights (their effective sample size over their number) is 0.986 or
higher, the evidence moves by at most $0.001$, and no posterior median moves
by more than $0.015$ posterior standard deviations: for these signals the
surrogate's posterior is the model's. Each reweighting took four minutes on
seven CPU cores.

\subsection{Gradients and gradient-based sampling}
\label{sec:pe_jim}

\begin{figure*}[p]
\centering\includegraphics[width=\textwidth]{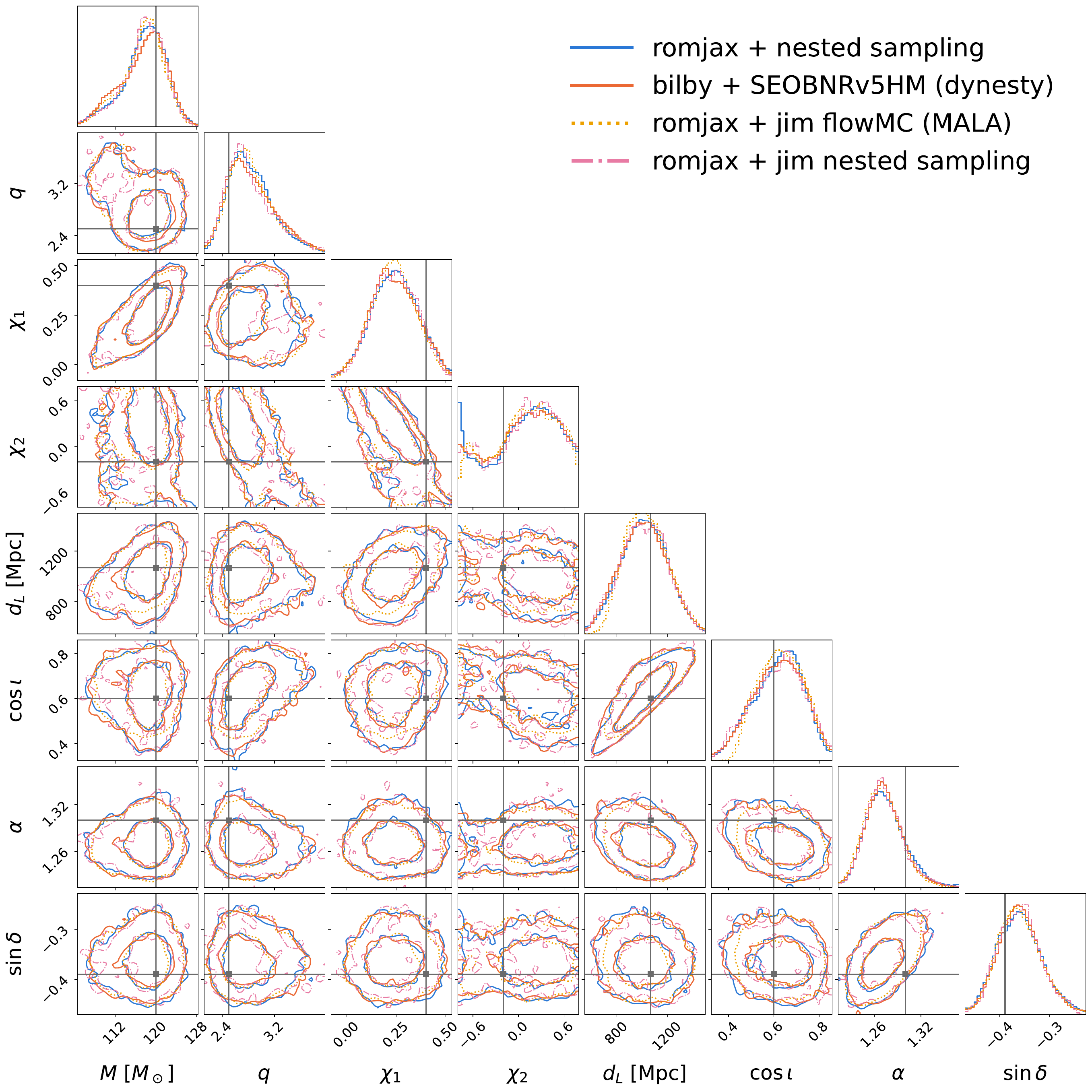}
\caption{The injection of Fig.~\ref{fig:pe_injection} analysed by four samplers: with the SEOBNRv5HM surrogate and our likelihood, the nested slice sampler (blue), \code{jim}'s flowMC with MALA local steps (yellow, dotted) and \code{jim}'s nested sampler (pink, dash-dotted); and \code{bilby} with SEOBNRv5HM itself and \code{dynesty} (orange). Contours at 50\% and 90\%; grey lines at the injected values. The flowMC posterior is narrower along the distance-inclination degeneracy; the jagged contours of \code{jim}'s nested sampler come from its 2\,000 posterior samples, not from a disagreement.}
\label{fig:samplers}
\end{figure*}

The surrogate is differentiable through every stage, and this gradient is what
a gradient-based sampler receives (such as the \code{flowMC} run of
Fig.~\ref{fig:samplers}). We checked the gradients in two ways, against finite
differences of the surrogate itself and of the original model. Against central
finite differences of the surrogate, the derivative of $h_+(t)$ with respect to
$q$, $\chi_1$ and $\chi_2$ agrees to $10^{-8}$--$10^{-5}$ at seven points
across the training box, two of them on either side of the attachment switch.
Against finite differences of SEOBNRv5HM, generated as the training data were,
it agrees to 2--8\% in the band of Sec.~\ref{sec:validation}, which is as well
as the model's own derivative is determined: finite differences of the model
with two step sizes differ from each other by 2--10\%, i.e.\ the integrator's
noise divided by the step.

With the adapter of Sec.~\ref{sec:pe_setup_sampler}, \code{jim}'s flowMC
sampler~\cite{Wong2023}, which alternates gradient-based (MALA) local steps with
normalising-flow global proposals, analysed the injection of
Sec.~\ref{sec:pe_injection} with \code{bilby}'s prior (uniform in total mass and
mass ratio, mapped to \code{jim}'s waveform parameters by a likelihood
transform), with 500 chains, in 12 minutes on one A100. It agrees with nested
sampling and \code{bilby} in the masses, $\chi_1$, the sky position and the time
(Jensen--Shannon divergence 0.003--0.009\,bit), and is somewhat narrower along
the distance-inclination degeneracy and in the poorly measured $\chi_2$ and
$\psi$ ($d_L$ standard deviation 160 against 180\,Mpc), the usual
under-exploration of broad directions by Markov chains of this length.
\code{jim}'s own nested sampler, on the same likelihood and prior, recovers the
widths ($d_L$ standard deviation 180\,Mpc) in 6 minutes, with an evidence of
$299.22\pm0.18$, against $299.12\pm0.45$ for ours over 50 seeds and
$299.05\pm0.21$ for \code{bilby} with SEOBNRv5HM. The surrogate's gradients
make local exploration efficient, but on a multimodal posterior a
gradient-based sampler needs a global stage, such as the flow proposals of
flowMC or a search, to sample it properly.

\subsection{Calibration}
\label{sec:pe_calibration}

\begin{figure}[t]
\centering\includegraphics[width=\columnwidth]{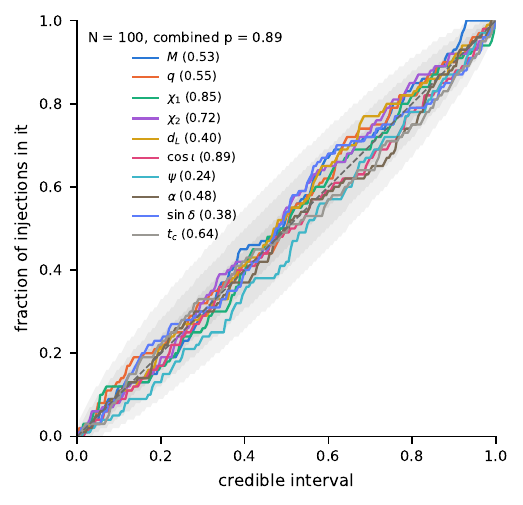}
\caption{PP test: 100 SEOBNRv5HM injections drawn from the prior, recovered with the seven-mode SEOBNRv5HM surrogate and the likelihood marginalised over $\phi_c$. Fraction of injections whose true value lies within each credible interval, per parameter, with the 1, 2 and 3$\sigma$ bands for 100 injections; the legend
gives the Kolmogorov--Smirnov $p$-values.}
\label{fig:pp}
\end{figure}

We test the calibration of the posteriors with a PP test: 100 signals drawn
from the prior, injected with SEOBNRv5HM itself into Gaussian noise, with the detectors and PSDs
of Sec.~\ref{sec:pe_injection} and
recovered with the surrogate, so that the surrogate's error is part of what is
tested. Unlike the rest of this section, this test marginalises the likelihood
over $\phi_c$ numerically, on a grid, instead of sampling it, so it covers the
ten remaining parameters. The surrogate (the production model) and the sampler
settings are those used everywhere else. The injections have network SNRs from
3 to 68 (median 10). The credible levels of the injected values are uniform in
every parameter (Fig.~\ref{fig:pp}; Kolmogorov--Smirnov $p$ between 0.24 and
0.89, combined $p=0.89$).

\subsection{GW150914}
\label{sec:pe_gw150914}

\begin{figure*}[p]
\centering\includegraphics[width=\textwidth]{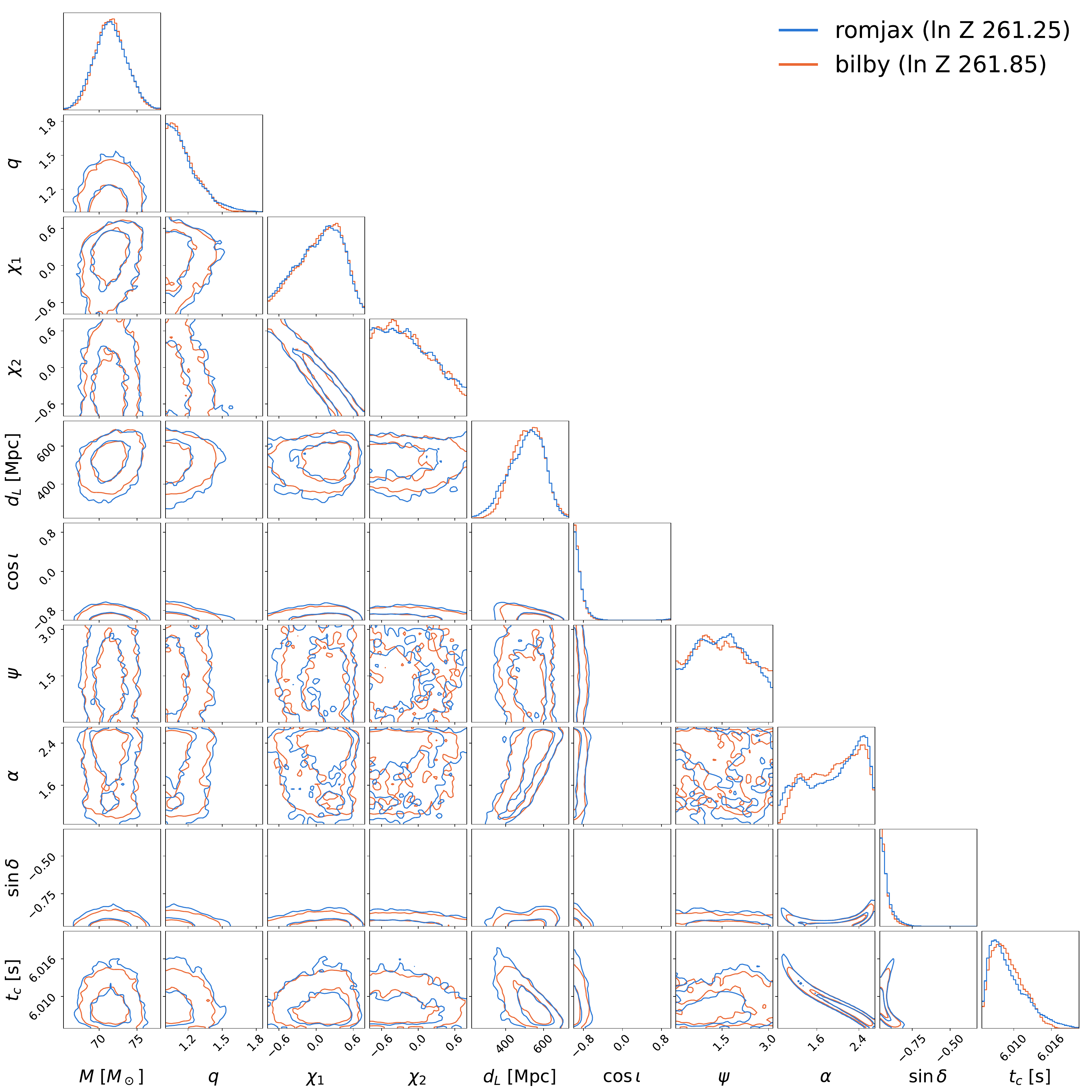}
\caption{GW150914 with the SEOBNRv5HM surrogate (blue; nested slice sampling
with 640 inner steps) and with \code{bilby} and
SEOBNRv5HM (orange), on the same data and prior; contours at 50\% and 90\%.}
\label{fig:pe_gw150914}
\end{figure*}

For GW150914 we analyse 8\,s of GWOSC data~\cite{GWOSC_O1O2} around the event's
GPS time in H1 and L1, with noise spectra estimated from the surrounding data
by median Welch averaging. We use the sampling rate and priors of
Sec.~\ref{sec:pe_setup}, with the mass range $M\in[55,120]\,M_\odot$, and run
nested slice sampling with the SEOBNRv5HM surrogate and our likelihood. For
comparison, we analyse the same data with \code{bilby}, the original SEOBNRv5HM
model and \code{dynesty}. Figure~\ref{fig:pe_gw150914} and
Table~\ref{tab:pe_gw150914} compare the two posteriors.

On real data the sampler settings matter much more than for the injection.
GW150914's sky posterior has two modes in right ascension, joined to $t_c$ by
the H1--L1 time delay; its inclination posterior is piled against
$\cos\iota=-1$; and near face-off the data measure only one combination of
$\phi_c$ and $\psi$, so the posterior also carries a long ridge in the
$(\phi_c,\psi)$ plane. The slice chains must be long enough to move along these
structures, so we raise the number of inner slice steps from the injection's
40 (Table~\ref{tab:pe_ladder}). The evidence rises from $260.31$ at 40 steps to
$261.1$--$261.3$ from 160 steps on, and the divergences from \code{bilby} fall
steadily as the chain grows: in right ascension and $t_c$, from $0.09$\,bit at
40 steps to $0.06$ at 160, $0.04$ at 320 and $0.02$ at 640. We report
the run with 640 inner steps, which takes under two hours on one A100. At 40
steps the run takes about 6 minutes, against 98\,h on 16 CPU cores for
\code{bilby}.

The masses, the spins and the polarisation agree with \code{bilby} to within
the sampling floor, and the distance, the inclination and $\sin\delta$ to
within three times it (Table~\ref{tab:pe_gw150914}, Fig.~\ref{fig:pe_gw150914}):
$\chi_\mathrm{eff}=-0.034^{+0.116}_{-0.119}$ against
$-0.033^{+0.111}_{-0.111}$ (90\% intervals), and the individual aligned spins,
which the data barely constrain, are prior-dominated in both. The largest
remaining differences, in right ascension and $t_c$ at four times the floor,
are in the relative weight of the two right-ascension modes: the lower mode
holds $26\%$ of our posterior and $23\%$ of \code{bilby}'s, against $31\%$ at
160 steps. The evidence, $\ln\mathcal Z=261.25$, is within $0.6$ of
\code{bilby}'s $261.85\pm0.21$. The surrogate does not contribute to these
differences: reweighting 2\,000 posterior samples with SEOBNRv5HM's own
likelihood, as for the injection (Sec.~\ref{sec:pe_injection}), gives
$\Delta\ln\mathcal L=-0.001\pm0.022$ and an efficiency of 1.000, and
\code{jim}'s independent nested sampler on the same likelihood gives the same
evidence at a matched chain length ($261.19\pm0.19$).

\begin{table}[t]
\caption{GW150914: posterior medians and 90\% intervals from the surrogate
(640 inner steps) and from \code{bilby}, and the Jensen--Shannon divergence
between them against its sampling floor.}
\label{tab:pe_gw150914}
\centering\footnotesize
\begin{tabular}{lccrr}
\toprule
parameter & romjax & bilby & JS [$10^{-3}$ bit] & floor \\
\midrule
$M$ [$M_\odot$] & $71.5^{+3.6}_{-3.4}$ & $71.5^{+3.4}_{-3.2}$ & 5.1 & 5.7 \\
$q$ & $1.14^{+0.33}_{-0.13}$ & $1.14^{+0.27}_{-0.12}$ & 8.4 & 5.2 \\
$\chi_1$ & $0.09^{+0.47}_{-0.68}$ & $0.11^{+0.46}_{-0.67}$ & 3.5 & 6.0 \\
$\chi_2$ & $-0.18^{+0.81}_{-0.55}$ & $-0.20^{+0.79}_{-0.53}$ & 5.1 & 4.7 \\
$d_L$ [Mpc] & $517^{+123}_{-169}$ & $520^{+123}_{-134}$ & 16.0 & 5.1 \\
$\cos\iota$ & $-0.92^{+0.27}_{-0.07}$ & $-0.93^{+0.22}_{-0.07}$ & 6.6 & 2.8 \\
$\psi$ & $1.50^{+1.37}_{-1.30}$ & $1.48^{+1.46}_{-1.30}$ & 5.4 & 6.2 \\
$\alpha$ & $2.04^{+0.57}_{-1.01}$ & $1.99^{+0.60}_{-0.84}$ & 20.0 & 5.1 \\
$\sin\delta$ & $-0.94^{+0.10}_{-0.02}$ & $-0.94^{+0.08}_{-0.02}$ & 9.5 & 3.0 \\
$t_c - t_\mathrm{ref}$ [ms] & $8.46^{+6.53}_{-2.75}$ & $8.70^{+4.75}_{-2.90}$ & 20.2 & 4.3 \\
\bottomrule
\end{tabular}

\end{table}

\begin{table}[t]
\caption{GW150914: convergence in the length of the inner slice chain. The
evidence of each run and the Jensen--Shannon divergence from \code{bilby}'s
posterior, in $10^{-3}$ bit, for the five extrinsic parameters (sampling
floor 2--6); last row, \code{bilby}'s evidence and run time. Run times on
one A100.}
\label{tab:pe_ladder}
\centering\footnotesize
\begin{tabular}{rrccccccr}
\toprule
inner steps & $\ln\mathcal Z$ & $d_L$ & $\cos\iota$ & $\alpha$ & $\sin\delta$ & $t_c - t_\mathrm{ref}$ & run [min] \\
\midrule
40 & 260.31 & 35 & 11 & 88 & 13 & 87 & 6 \\
160 & 261.13 & 31 & 10 & 60 & 26 & 61 & 24 \\
320 & 261.30 & 17 & 8 & 38 & 25 & 39 & 48 \\
640 & 261.25 & 16 & 7 & 20 & 9 & 20 & 110 \\
\midrule
\multicolumn{2}{l}{\code{bilby}} & $261.85\pm0.21$ & -- & -- & -- & -- & -- & 5871 \\
\bottomrule
\end{tabular}

\end{table}

\section{Conclusions}\label{sec:conclusions}

We have presented \code{romjax}, an implementation of the reduced-order
surrogate recipe in JAX that turns a time-domain waveform model, called only
through its public interface, into a function that is just-in-time compiled
(\code{jit}), batched (\code{vmap}) and differentiable (\code{jax.grad}), and
so suited to GPU-accelerated inference. Applied unchanged to four models built
on unrelated principles, it reaches median mismatches of $1.7\times10^{-7}$ for
SEOBNRv5HM, $3.5\times10^{-8}$ for IMRPhenomTHM and $8.9\times10^{-6}$ for
TEOBResumS, and $5.4\times10^{-10}$ for the NRHybSur3dq8 control case.

Four findings hold for all the surrogates. First, the choices that set the
accuracy are few: the basis reduction does not matter at the tolerances used,
but the regression does; a thin-plate spline ties a Gaussian process and, with three parameters and $\mathcal O(10^4)$ training waveforms, reaches mismatches one to two orders of magnitude below those of the feed-forward networks we tested on the smooth sources (the gap closes on TEOBResumS), mostly because the networks hold the phase of the dominant mode less well, and every higher mode inherits that error. Second, the accuracy a surrogate reaches follows how its source is built: closed-form fits, an integrated ODE and an attached
merger-ringdown leave floors that differ by decades, and a surrogate cannot be
smoother than its source. Third, the surrogate's error map is a diagnostic of
the source: it located the failing attachments of TEOBResumS and a switch in
the merger-ringdown attachment of SEOBNRv5HM. Fourth, the remaining error does
not reach inference: weighted by the O4 noise spectrum it is invisible below a
signal-to-noise ratio of about 250 for 90\% of systems, and posteriors drawn
with the surrogate, reweighted with SEOBNRv5HM's own likelihood, are unchanged
at signal-to-noise ratio 100 and on the model's attachment switch.

On one GPU a seven-mode waveform costs 11--18\,$\mu$s and a likelihood
17\,$\mu$s, with one fast Fourier transform per call whatever the number of
modes. With the SEOBNRv5HM surrogate, a parameter-estimation run on an
injection reproduces \code{bilby}'s posterior in all ten shared parameters, up
to the convention that defines the time of the peak; on GW150914 it agrees in
the masses, spins, inclination and polarisation, and the remaining differences
in the sky and distance shrink as the sampler's chains grow. The same
likelihood takes any of the surrogates, so analysing an event with another
waveform model costs one more run. The surrogate's gradients, exact for the
surrogate and consistent with the model's own within its finite-difference
precision, drive \code{jim}'s gradient-based sampler, whose posterior agrees in
the measured parameters. The same gradients make Fisher-matrix and linear-signal forecasts of measurement errors and waveform-systematic biases~\cite{Toubiana:2024car,Dhani:2024jja} free of finite-difference step sizes. The templates cover a 20\,Hz band for total masses
above $75\,M_\odot$; lighter systems need a longer time grid.

Everything here is for spins aligned with the orbital angular momentum. With
precessing spins the parameter space grows from three to seven dimensions, and
the modes are no longer a fixed rotation of a co-orbital frame. The likelihood
carries over: the inertial-frame modes, now with every $m$, are summed into
$h_+$ and $h_\times$ in the time domain and transformed once, and the
distance, sky position, polarisation angle and time still enter only after the
transform, through Eq.~\eqref{eq:template}. What changes is the surrogate:
more modes, a precessing frame to model, and a regression in seven
dimensions, where the density of training points that made the interpolant
win here is no longer affordable. In future work (in preparation) we aim to
build such a surrogate for SEOBNRv5PHM, going beyond the aligned-spin model of
this paper, and to analyse precessing events with it. Network surrogates of
precessing models, including SEOBNRv5PHM itself, already
exist~\cite{Whittall2026,Purrer2026,Modrekiladze2026}, and are the natural
point of comparison for that work.

\section*{Data availability}
The \code{romjax} code, including the scripts that produce every figure and
table of this paper, is available at \url{https://github.com/saulo-albuquerque-phys/romjax}. The four
champion surrogates with their build reports, and the posterior samples, PP
tests and evidence runs of Sec.~\ref{sec:pe}, are available at
\href{https://doi.org/10.5281/zenodo.24495690}{doi:10.5281/zenodo.24495690}.
The training datasets are not included; they are regenerated from the source
models with the scripts in the repository. The GW150914 strain data are from
the Gravitational Wave Open Science Center~\cite{GWOSC_O1O2}.

\section*{Acknowledgments}

We thank Sebastian H.\ V\"olkel for the discussions from which this work grew.
We also thank Adriano Frattale Mascioli, Lorenzo Piccari, Francesco Pannarale and Gianluca Guidi for the exchange of ideas during the preceding development of this work.
S.A.\ acknowledges support from the Alexander von Humboldt Foundation. This
study was financed in part by the Coordena\c{c}\~ao de Aperfei\c{c}oamento de
Pessoal de N\'ivel Superior -- Brasil (CAPES) -- Finance Code 001.

The authors are grateful for the CPU resources used for the \code{bilby} runs, provided by the LIGO
Laboratory and supported by National Science Foundation Grants PHY-0757058 and PHY-0823459.

This research has made use of data or software obtained from the Gravitational
Wave Open Science Center (\href{https://gwosc.org}{gwosc.org}), a service of the
LIGO Scientific Collaboration, the Virgo Collaboration, and KAGRA. This material
is based upon work supported by NSF's LIGO Laboratory which is a major facility
fully funded by the National Science Foundation, as well as the Science and
Technology Facilities Council (STFC) of the United Kingdom, the
Max-Planck-Society (MPS), and the State of Niedersachsen/Germany for support of
the construction of Advanced LIGO and construction and operation of the GEO600
detector. Additional support for Advanced LIGO was provided by the Australian
Research Council. Virgo is funded, through the European Gravitational
Observatory (EGO), by the French Centre National de Recherche Scientifique
(CNRS), the Italian Istituto Nazionale di Fisica Nucleare (INFN) and the Dutch
Nikhef, with contributions by institutions from Belgium, Germany, Greece,
Hungary, Ireland, Japan, Monaco, Poland, Portugal, Spain. KAGRA is supported by
Ministry of Education, Culture, Sports, Science and Technology (MEXT), Japan
Society for the Promotion of Science (JSPS) in Japan; National Research
Foundation (NRF) and Ministry of Science and ICT (MSIT) in Korea; Academia
Sinica (AS) and National Science and Technology Council (NSTC) in Taiwan.

The authors used Claude Opus 5.5 (Anthropic), an AI assistant, to help polish the text of this manuscript and to help write and polish code, working from the authors' prompts. All text and code were reviewed by the authors, who take full responsibility for the content of this work.

\clearpage
\appendix

\section{Dataset generation}
\label{app:datasets}

\emph{\bf Backends.} Each model is called through its public interface:
SEOBNRv5HM through \code{pySEOBNR} 0.3.7, TEOBResumS through
\code{EOBRun\_module} (\code{teobresums} 4.4.1, GIOTTO), IMRPhenomTHM through
\code{lalsimulation} (\code{lalsuite} 7.26.15), and NRHybSur3dq8 through
\code{gwsurrogate} 1.1.9. Models that work in physical units are called for a
$100\,M_\odot$ binary at 100\,Mpc and rescaled exactly to geometric units.
SEOBNRv5HM uses integrator tolerances $10^{-13}/10^{-14}$, TEOBResumS
$10^{-14}$; the other two have no such settings. The code version is recorded
in every dataset, and datasets made with different versions are not mixed.

\emph{\bf Alignment and phase.} Every system is placed on the grid of
Sec.~\ref{sec:surrogate_representation} with the $(2,2)$ amplitude peak at
$t=0$, found to sub-sample accuracy. The orbital phase at the peak must be
fixed modulo $4\pi$: we read the phase where each model fixes it (its first
sample, where $\arg h_{22}$ is nearly constant across the parameter space) and
unwrap from there to the peak. The build then measures, from the odd modes'
phases over several hundred systems, that the dataset is on a single branch,
rather than assuming it. We also check, and do not assume, each backend's sign
convention ($\arg h_{22}$ decreasing in time) and normalisation.

\emph{\bf TEOBResumS quality filter.} In about 5\% of the box, the
merger-ringdown attachment of one of TEOBResumS's higher modes fails, and it
does so discontinuously in the parameters. An interpolant has no defence
against such a training point: it spreads the error over its neighbours. A
filter therefore flags a system when any higher mode's peak exceeds 1.5 times
the 99.5th percentile of its ratio to the $(2,2)$ peak in healthy systems (a
ringdown attached at the wrong size, e.g.\ the $(4,3)$ near $q=1$,
$\chi_1=\chi_2$), or when a mode has not rung down 60\,$M$ after the peak
(still above 6\% of its own peak; the $(5,5)$ at high $\chi_1$ and negative
$\chi_2$). Flagged systems are removed from training and testing, so every
TEOBResumS number in this paper describes the model where it is well behaved.

\emph{\bf Generation.} A dataset of 25\,000 systems can be generated in shards
of the one draw, each complete or absent, and merged into one file; a rerun
resumes from the rows already written, and refuses to extend a file made with
different settings.

\section{The network architecture search}
\label{app:mlpsearch}

The tuned network of Sec.~\ref{sec:choices_regressor} is the winner of a
random search with successive halving on each model's projected coefficients.
48 configurations are drawn from width $\{128,256,512,1024\}$, depth
$\{2,3,4,6\}$, activation $\{\tanh,{\rm GELU},{\rm SiLU}\}$, one network for
all targets or one per target, learning rate
$\{3\times10^{-4},10^{-3},3\times10^{-3}\}$, weight decay
$\{0,10^{-5},10^{-4}\}$ and batch size $\{256,512,1024\}$; each is trained for
4\,000 Adam steps, the best third continue to 16\,000, and the best third of
those to 64\,000, ranked by the validation loss on held-out coefficients. The
same architecture won on SEOBNRv5HM, IMRPhenomTHM and TEOBResumS: six layers of
256 GELU units, one network per target, batch 1\,024. The learning rate and
weight decay were $10^{-3}$ and $10^{-4}$ for the first two and
$3\times10^{-4}$ and 0 for TEOBResumS. The search ranks by coefficient error,
which is not the quantity that matters (the mismatch); Appendix~\ref{app:mlgw}
repeats it with a mismatch-weighted loss per target.

\section{Per-target networks with a mismatch-weighted loss}
\label{app:mlgw}

MLGW~\cite{Schmidt2021} trains one network per target with its own
architecture. To give the network the fairest test we did the same, with the
loss of each target equal to its contribution to the $(2,2)$ mismatch: for
$\Phi_{22}$ the quadratic form of Eq.~\eqref{eq:mmmetric}, for $A_{22}$ the amplitude term, and for the higher modes the $L_2$
error of the target, which in an orthonormal basis is the error of that mode's
time series (Table~\ref{tab:mlploss}). With $Q=MM^{\mathsf T}$ the target's
quadratic form, the network is trained on $Z=Y M$ with an unweighted loss, and
its last (linear) layer is mapped back by $M^{-1}$ exactly. Each target gets
its own random search with successive halving (32 configurations; 4\,000,
16\,000 and 64\,000 steps). Table~\ref{tab:mlptargets} gives the resulting
$h_+$ mismatch.

\paragraph{SEOBNRv5HM.} Retuning $A_{22}$ and $\Phi_{22}$ alone improves the
network's $h_+$ median from $2.5\times10^{-5}$ to $3.5\times10^{-6}$ and its
maximum from $6.1\times10^{-4}$ to $1.0\times10^{-4}$; the $(2,2)$ part falls
15 times, and its maximum ($3.4\times10^{-5}$) is below the spline's
($4.7\times10^{-5}$). The median is still 23 times the spline's. Retuning the
twelve higher-mode targets as well changes the $h_+$ mismatch by less than the
last digit ($3.5\times10^{-6}$, $1.8\times10^{-5}$, $1.0\times10^{-4}$),
although those networks match or beat the spline target by target. The reason
is the representation: every mode is rebuilt as
$c_{\ell m}\,e^{\ii m\Phi_{22}/2}$ [Eq.~\eqref{eq:coorb}], so an error in
$\Phi_{22}$ enters each mode multiplied by $m/2$, and the $h_+$ mismatch
exceeds the $(2,2)$-only one ($1.6\times10^{-6}$) because the higher modes
inherit the $(2,2)$ phase error, not because of their own. The phase of the
dominant mode is the whole gap. The search chose a deeper network for it
(eight layers of 512) than the shared architecture.

\paragraph{IMRPhenomTHM.} With all ten of its targets retuned, the networks
\emph{beat} the spline on most higher-mode targets in the median and on every
target in the maximum (most clearly in the odd modes near $q=1$, where the
spline's errors are largest), and lose only on $\Phi_{22}$, by 17 times in the
median. In $h_+$ the retuned network reaches a median of $1.3\times10^{-6}$
and a maximum of $4.4\times10^{-5}$, against $3.5\times10^{-5}$ and
$2.3\times10^{-4}$ for the shared architecture and $8.8\times10^{-8}$ and
$1.1\times10^{-4}$ for the spline: 27 times better than the shared network,
15 times worse than the spline in the median, and better than the spline in
the worst case. The per-target networks win the tail; the drift of the
$(2,2)$ phase, which sets the typical mismatch, is where they lose. A hybrid
(the spline for $\Phi_{22}$, networks elsewhere) is the natural next step and
is not explored here.

\paragraph{TEOBResumS.} Here the picture changes. With all fourteen of its
targets retuned, the network's $h_+$ mismatch is $2.2\times10^{-5}$ in the
median, $4.3\times10^{-4}$ at the 90th percentile and $1.7\times10^{-2}$ at
the maximum, against $1.8\times10^{-5}$, $1.1\times10^{-3}$ and
$2.2\times10^{-2}$ for the spline: a tie in the median and better in the tail,
where the shared architecture was 20 times worse ($3.6\times10^{-4}$). On
$\Phi_{22}$ the retuned network is within a factor of 2.6 of the spline,
against 16--17 on the two smoother models, and the search preferred small
networks with low learning rates (64--128 units wide). The ordering across the
three models is the measured qualification of the main-text result: the
interpolant's advantage is largest when the source is smooth, and disappears
when the source is itself rough, as on TEOBResumS, where the network, like the
spline, still improves with more data (Sec.~\ref{sec:choices_data}).

\begin{table}[t]
\caption{The loss of each per-target network: each target's contribution to the mismatch, as a quadratic form $Q=MM^{\mathsf T}$ in its basis coefficients $\delta c$, with $G$ that of Eq.~\eqref{eq:mmmetric}. The network is trained on $Z=YM$ with an unweighted mean-squared loss.}
\label{tab:mlploss}
\centering\footnotesize
\begin{tabular}{lll}
\toprule
target & loss & what it measures \\
\midrule
$\Phi_{22}$ & $\delta c^{\mathsf T} G\,\delta c$ & phase error weighted by $A_{22}^2$\\
$A_{22}$ & $\tfrac12|\delta c|^2/\langle|A_{22}|^2\rangle$ & amplitude error (effectively $L_2$) \\
$\mathrm{Re}\,c_{\ell m}$, $\mathrm{Im}\,c_{\ell m}$ & $|\delta c|^2$ & $L_2$ error of the mode's time series \\
\bottomrule
\end{tabular}
\end{table}

\begin{table}[t]
\caption{Per-target networks against the spline and the shared network: $h_+$ mismatch on each model's variant held-out set (the last 300 systems of its variant training set, not the ladder test set). Sv5HM stands for SEOBNRv5HM, IMRTHM for IMRPhenomTHM, and TEOBRS for TEOBResumS.}
\label{tab:mlptargets}
\centering\footnotesize
\begin{tabular}{llcccc}
\toprule
model & regressor & median & 90\% & max \\
\midrule
Sv5HM & spline (TPS) & $1.5\times10^{-7}$ & $1.6\times10^{-6}$ & $6.2\times10^{-5}$ \\
 & shared network & $2.5\times10^{-5}$ & $9.5\times10^{-5}$ & $6.1\times10^{-4}$ \\
 & retuned $A_{22}$, $\Phi_{22}$ & $3.5\times10^{-6}$ & $1.8\times10^{-5}$ & $1.0\times10^{-4}$ \\
 & target retuned & $3.5\times10^{-6}$ & $1.8\times10^{-5}$ & $1.0\times10^{-4}$  \\
\midrule
IMRTHM & spline (TPS) & $8.8\times10^{-8}$ & $1.8\times10^{-6}$ & $1.1\times10^{-4}$  \\
 & shared network & $3.5\times10^{-5}$ & $1.1\times10^{-4}$ & $2.3\times10^{-4}$ \\
 & target retuned & $1.3\times10^{-6}$ & $7.2\times10^{-6}$ & $4.4\times10^{-5}$  \\
\midrule
TEOBRS & spline (TPS) & $1.8\times10^{-5}$ & $1.1\times10^{-3}$ & $2.2\times10^{-2}$  \\
 & shared network & $3.6\times10^{-4}$ & $2.9\times10^{-3}$ & $2.0\times10^{-2}$  \\
 & target retuned & $2.2\times10^{-5}$ & $4.3\times10^{-4}$ & $1.7\times10^{-2}$  \\
\bottomrule
\end{tabular}

\end{table}

\bibliographystyle{apsrev4-2}
\bibliography{references}

\end{document}